\documentclass[12pt]{article}
\usepackage{amsmath,amsthm,amssymb,amsfonts,mathrsfs}
\usepackage{color}
\usepackage{enumerate}
\usepackage{enumitem}
\usepackage{graphicx}
\usepackage[round]{natbib}
\usepackage{url} 
\usepackage{multirow}
\usepackage{xr}
\usepackage{booktabs}
\usepackage{array,longtable}
\usepackage{hyperref}
\usepackage{subcaption}
\usepackage{xcolor}
\usepackage[ruled,vlined,linesnumbered]{algorithm2e}

\makeatletter
\newif\ifappendixloaded
\newwrite\appendixrefsfile
\def\previousappendixstate{0}
\InputIfFileExists{\jobname.appref}{}{\input{appendix-reference-defaults.tex}}
\AtBeginDocument{%
  \NewCommandCopy\originaldocumentref\ref
  \RenewDocumentCommand{\ref}{s m}{%
    \ifcsname r@ma-appendix-#2\endcsname
      \ifnum\previousappendixstate=0\relax
        \originaldocumentref*{ma-appendix-#2}%
      \else
        \IfBooleanTF{#1}{\originaldocumentref*{#2}}{\originaldocumentref{#2}}%
      \fi
    \else
      \IfBooleanTF{#1}{\originaldocumentref*{#2}}{\originaldocumentref{#2}}%
    \fi
  }%
}
\AtEndDocument{%
  \ifappendixloaded
    \def\currentappendixstate{1}%
    \immediate\closeout\appendixrefsfile
  \else
    \def\currentappendixstate{0}%
  \fi
  \ifx\previousappendixstate\currentappendixstate\else
    \@latex@warning@no@line{Label(s) may have changed. Rerun to get cross-references right}%
  \fi
  \immediate\write\@auxout{\string\gdef\string\previousappendixstate{\currentappendixstate}}%
}
\makeatother

\allowdisplaybreaks

\newcommand{\calW}{{\cal W}}
\newcommand{\calA}{{\mathscr A}}

\newcommand{\calD}{{\mathcal D}}
\newcommand{\calP}{{\mathcal{P}}}
\newcommand{\calS}{{\mathcal{S}}}

\newcommand{\calX}{\boldsymbol{\mathcal{X}}}
\newcommand{\calC}{{\mathcal C}}

\definecolor{revisiongreen}{rgb}{0,0.5,0}

\def\bse{\begin{eqnarray*}}
\def\ese{\end{eqnarray*}}
\def\be{\begin{eqnarray}}
\def\ee{\end{eqnarray}}
\def\bsq{\begin{equation*}}
\def\esq{\end{equation*}}
\def\bq{\begin{equation}}
\def\eq{\end{equation}}

\def\cov{\mathrm{cov}}

\def\dfv{\boldsymbol{\mathrm{df}}}
\def\df{\mathrm{df}}
\def\eqw{\mathrm{equal}}
\def\orc{\mathrm{oracle}}

\def\LASSO{\mathrm{Lasso}}
\def\MA{\mathrm{MA}}
\def\MS{\mathrm{MS}}

\def\wh{\widehat}
\def\wt{\widetilde}

\def\n{\nonumber}

\def\cov{\mathrm{cov}}
\def\cand{\mathrm{cand}}
\def\weigh{\mathrm{weight}}

\def\argmin{\mathrm{argmin}}

\def\diag{\mathrm{diag}}

\def\Riz{\mathrm{Riesz}}

\def\sgn{\mathrm{sgn}}

\def\train{{\rm train}}

\def\bb{{\boldsymbol\beta}}

\def\0{{\bf 0}}
\def\1{{\bf 1}}

\def\w{{\bf w}}
\def\X{{\bf X}}

\def\z{{\bf z}}
\def\bgam{{\boldsymbol \gamma}}

\def\wh{\widehat}
\def\wt{\widetilde}

\def\cov{\mathrm{cov}}

\def\sumi{\mathop{\sum}\nolimits_{i=1}^n}

\def\summ{\mathop{\sum}\nolimits_{m=1}^{M}}

\def\train{{\mbox{\rm train}}}

\def\tt{^{\top}}

\newtheorem{theorem}{\underline{\bf Theorem}}
\newtheorem{remark}{\underline{\bf Remark}}

\newtheorem{lemma}{\underline{\bf Lemma}}

\newtheorem{corollary}{\underline{\bf Corollary}}

\theoremstyle{definition}
\newtheorem{example}{Example}

\newtheorem{Def}{\underline{\bf Definition}}
\newtheorem{assumption}{\underline{\bf Assumption}}
\newtheorem{assumptionprime}{\underline{\bf Assumption}}

\def\bse{\begin{eqnarray*}}
\def\ese{\end{eqnarray*}}
\def\be{\begin{eqnarray}}
\def\ee{\end{eqnarray}}
\def\bsq{\begin{equation*}}
\def\esq{\end{equation*}}
\def\bq{\begin{equation}}
\def\eq{\end{equation}}

\def\log{\mathrm{log}}

\def\wh{\widehat}

\def\wt{\widetilde}

\def\mR{\mathbb{R}}
\def\n{\nonumber}

\def\u{{\bf u}}

\def\w{{\bf w}}
\def\X{{\bf X}}

\def\z{{\bf z}}

\def\diag{\hbox{diag}}

\def\diag{\hbox{diag}}

\def\squarebox#1{\hbox to #1{\hfill\vbox to #1{\vfill}}}

\def\0{{\bf 0}}

\def\sG{\mathrm{sub}\Gamma}

\def\wh{\widehat}
\def\wt{\widetilde}
\def\diag{\hbox{diag}}

\def\diag{\hbox{diag}}

\def\boxit#1{\vbox{\hrule\hbox{\vrule\kern6pt\vbox{\kern6pt#1\kern6pt}\kern6pt\vrule}\hrule}}

\def\m{{(m)}}

\newcommand{\E}{{\mathbb{E}}}

\newcommand{\blind}{1}

\begin{document}

\def\spacingset#1{\renewcommand{\baselinestretch}%
{#1}\small\normalsize} \spacingset{1}


\if1\blind
{
  \title{\bf Optimal Model Averaging for High-Dimensional Models and Scaling Law}
  \author{Dalei Yu$^{1}$, Wenhui Li$^{2}$, and Xinyu Zhang$^{2}$\\[0.6em]
    \small $^{1}$School of Mathematics and Statistics, Xi'an Jiaotong University, Xi'an, China\\
    \small $^{2}$Academy of Mathematics and Systems Science, Chinese Academy of Sciences, Beijing, China}
  \maketitle
} \fi

\if0\blind
{
  \bigskip
  \bigskip
  \bigskip
  \begin{center}
    {\LARGE\bf Optimal Model Averaging for High-Dimensional Data and Multi-model Prediction Scaling Law}
\end{center}
  \medskip
} \fi

\bigskip
\begin{abstract}
In a typical data analysis task involves high dimensional covariates, researchers always face multiple choices of candidate models (e.g., based on different subsets of covariates or tuning parameters) and this poses model uncertainty to the subsequent statistical analysis. Under general criterion function, the study investigates the model averaging estimator in penalized $M$-estimation, where the covariate dimension exceeds the sample size. In the presence of potential model misspecification, We introduce a framework to define the quasi-true value with sparsity bound guarantee under this scenario and the uniform nonasymptotic error bound for the penalized $M$-estimator under multi-model setting is then studied accordingly. Based on these results, under a large class of general prediction loss functions, we propose a new weighting scheme and provide its nonasymptotic properties, including finite sample optimality and excess risk bound. We also establish the scaling law of the proposed model averaging method. Simulation studies under high-dimensional probit, logistic and Poisson regressions and two case studies in the Leukemia Data and 2016 Survey of Consumer Finances demonstrate the effectiveness of our method in practical situations.

\end{abstract}

\noindent%
\vfill

\newpage
\spacingset{1.8} 
\section{Introduction}
\label{sec:introduction}
{The  penalized $M$-estimation plays a pivotal role in high dimensional data analysis, where the dimension of covariate $d$ is much larger than the sample size $n$. The performance of penalized M-estimation relies directly on the appropriate choice of tuning parameter or penalty parameter \citep{Chetverikov:2026} and this poses multi-model uncertainty \citep{Hansen:2014} to the post-selection statistical analysis. Focusing on different aspects of statistical analysis, the model uncertainty in high-dimensional model has been extensively studied in the literature. In specific, earlier researches in the field of tuning parameter selection  mainly focused on establishing the properties regarding selection consistency \citep{Knight:Fu:2000,Zhao:Yu:2006,Meinshausen:Buhlmann:2006}, where the candidate models are implicitly assumed to be correctly specified. Regarding the prediction accuracy or efficiency in terms of prediction loss or generalization error after model selection, \cite{Flynn:Hurvich:Simonoff:2013} studied the post-selection asymptotic efficiency of information criteria for low dimensional generalized linear models (GLMs) where $d/n\to0$, as $d,n\to\infty$ and the candidate models are allowed to be misspecified. In addition, focusing on the generalized linear mixed models, \cite{Yu:Zhang:Yau:2018} studied the asymptotic post-selection efficiency and consistency of generalized conditional information criteria under different settings, where the number of fixed and random effects is assumed to be smaller than the effective sample size. In the domain of high-dimensional situation, based on the random matrix theory, \cite{Hastie:etal:2022} proposed a state-of-the-art framework for analyzing the limiting generalization error of high-dimensional ridge regression models, where the tuning parameter (i.e., the ridge parameter) is selected by cross validation. In addition, in single model setting, \cite{Mei:Montanari:2021} studied the precise asymptotic generalization error of high-dimensional random feature models within the framework of ridge regression. These studies investigate the asymptotic prediction loss or generalization error in the situation where $d/n\to c_0$ for some $c_0\in (0,1)\bigcup (1,\infty)$. However, it is also of research interest to study the nonasymptotic behavior of generalization error. In fact, the nonasymptotic approach provides more concrete and accurate statements \citep{Hastie:etal:2022}. In a pioneering study, \cite{Chetverikov:etal:2021} carefully investigated the  nonasymptotic error bounds for the least absolute shrinkage and selection operator ($\LASSO$)  estimator when the penalty parameter for the estimator is chosen using $K$ fold cross validation. Very recently, \cite{Chetverikov:Sorensen:2025} developed a framework (i.e., bootstrapping after cross validation) for selecting the tuning parameter for penalized $M$-estimators in high dimensions and analyze the corresponding nonasymptotic properties. Detailed review of tuning parameter selection can be found in \cite{Chetverikov:2026}. 
These aforementioned studies provide very useful instruments for assessing and accommodating the model uncertainty caused by multi-model training setting. However, they rely on one single model (selected or prefixed) to conduct the followed up prediction and one may end up in ``putting all inferential eggs in one unevenly woven basket'' \citep{longford:2005}. Model averaging, as an important alternative to model selection, has also played a prominent role in the past two decades \citep{hansen:2007,Wan:et:al:2010,hansen.racine:2012,Zhang:Yu:Zou:Liang:2016,Zhang:Zou:Liang:Carroll:2019,Yu:Zhang:Liang:2025,Chetverikov:2026} and was proven to achieve promising performances in different settings \citep{Peng:Yang:2021,Le:Clarke:2022,Yu:Zhang:Liang:2025,Yu:Lian:Sun:Zhang:Hong:2024}. In the literature concerning divergent dimensional model averaging, \citet{ando.li:2014} combined lower-dimensional candidate models whose sizes may increase with $n$, and \citet{Ando:Li:2017} extended weight-relaxed averaging to divergent dimensional GLMs under misspecification. Focusing on the high-dimensional linear models, \citet{Zhang:Zou:Liang:Carroll:2019} studied model averaging with a diverging number of parameters in both the misspecified-model and true-model regimes. For more complicated models, \citet{Wang:etal:2023} considered high-dimensional quantile regression and \citet{Jiang:Lv:Li:Cheng:2025} investigated model averaging ultrahigh-dimensional longitudinal data. In these studies, it is convention to adopt the pre-screening strategy \citep{Zhang:Yu:Zou:Liang:2016} to screen out a subset of relatively low-dimensional candidate models and then conduct model averaging based on this subset. The pre-screening strategy reduces the dimension of candidate models and leads to model averaging methods that are more computationally attractive and easier to analyze. However, as pointed out by \cite{Wan:etal:2025}, the screening step in these studies may remove some truly important covariates especially when the signals are non-sparse. Moreover, in principle, one can employ different pre-screening techniques to conduct dimension reduction and this leads to an additional source of model uncertainty. These discussions inspire us to consider an important question: is it possible to establish a unified model averaging that accommodates the high-dimensionality directly and provide nonasymptotic theoretical guarantee to this method? We immediately face the following challenges:
\begin{itemize}
	\item[(i)]In the presence of potential model misspecification, the quasi-true value (which will be formally defined below) plays a pivotal role in the literature concerning theoretical analysis of divergent/high-dimensional model selection or averaging \citep{Yu:Zhang:Yau:2018,Yu:Zhang:Liang:2025,Chetverikov:Sorensen:2025} and it is convention to impose certain sparsity assumption on it. However, in the existing literature (e.g. in \cite{White:1982}, \cite{Lv:Liu:2014} and \cite{Jiang:Lv:Li:Cheng:2025}), the definition of quasi-true value does not necessarily guarantee this sparsity and we need to study a new framework to address this difficulty.
	\item[(ii)]  As we need to work on the high dimensional data directly, the cross validation becomes computationally burdensome and we need to design more efficient weighting scheme in this setting.
	\item[(iii)] A typical model averaging procedure is divided into two steps: the first step is to train all the candidate models and then adopt a data driven weighting scheme to aggregate the resulting estimators or predictions. Then an important question that still remains open, i.e., how to measure the uncertainty induced by different steps and establish the corresponding scaling law under finite sample setting? In the domain of model averaging, 
	the relevant study remains sparse and existing methods cannot be extended directly in the current setting, especially when $d$ is much larger than $n$.
\end{itemize}
In the current study, we focus on model averaging of high-dimensional models where the parameters are estimated or trained by the $M$-estimation with $\LASSO$-type penalty or $L_1$-penalty, which is one of the most popular methods for learning parameters of such models \citep{Chetverikov:Sorensen:2025}. We contribute as follows:
\begin{itemize}
	\item[(i)] In the presence of potential model misspecification, we formally define the quasi-true value of the penalized $M$-estimator and rigorously investigate its sparsity bound. The nonasymptotic error bound of $\LASSO$ estimator and bound on the number of selected variables that holds with high probability are then derived accordingly.
	\item[(ii)] We design a weight choice criterion consisting of two parts, i.e., a general loss function (not necessarily differentiable) and a penalty based on the number of selected variables, based on which we provide the model averaging estimator for high-dimensional models.
	\item[(iii)] We investigate the nonasymptotic properties of the proposed model averaging estimator, including the finite sample optimality, the bound of excess risk and the scaling law. We also establish the decompositions of relative prediction loss and excess risk, which act as a finite-sample oracle inequality separating the multi-model training error and the error corresponding to the weighting scheme.
\end{itemize}

}

The rest of the paper is organized as follows. Section \ref{sec:MAhigh} provides the main theoretical results. Section \ref{sec:simu} reports the simulation studies. Section \ref{sec:realdata} presents the real-data applications. Technical proofs and additional numerical studies are collected in the Appendix.






\section{Main theoretical results}\label{sec:MAhigh}
In the current section, we first provide the formal definition of the quasi-true value of the penalized high-dimensional $M$-estimator with general criterion function. Then we analyze the finite sample properties of the penalized high-dimensional $M$-estimator and sparsity of quasi-true value accordingly. Based on these, we propose the weight choice criterion and the corresponding model averaging procedure. We then establish the nonasymptotic bounds for the relative loss, excess risk and also the scaling law of the proposed model averaging method.
\subsection{The rate of convergence of $\LASSO$ estimator under model misspecification}
\label{subsec:LASSO:covg}
In the current study, we assume that the observable responses $\{Y_i\}_{i=1}^n$ are generated by an \emph{unknown} probability density function $\prod_{i=1}^nf(y_i,\eta_{0i})$, conditional on $\sigma(\calX_1,\ldots,\calX_n)$, where $\eta_{0i}=\eta_{0i}(\calX_i)$ is an \emph{unknown} function and $\calX_i=\{x_{i1},x_{i2},\ldots\}$ is the collection of covariates (possibly infinitely dimensional). We further assume that $\{\calX_i,Y_i\}_{i=1}^n$ are independent.

In a typical practical situation, investigators often only have a \emph{subset} of covariates, say, $\{x_{i1},\ldots,x_{id}\}$ at hand and we consider a working model $\eta_i=\X_i\tt\bb$ to fit the data, where $\X_i=(x_{i1},\ldots,x_{id})\tt$ and $\bb\in \mR^d$. In this scenario, the working model can be exposed to potential misspecification. The reason is that the true $\eta_{0i}$ may not be a linear function of $\calX_i$ and $\X_i$ only contains incomplete information in $\calX_i$. In fact, model misspecification is unavoidable in practice \citep{Lv:Liu:2014,Demirkaya:etal:2022}. In the current study, we consider the situation where $d\gg n$. In this scenario, it is convenient to consider $\LASSO$ to conduct parameter estimation or learner training. $\LASSO$ can accommodate ultrahigh-dimensional covariates, yield sparse solutions, and apply to a broad class of loss functions. In specific, we define the $\LASSO$-type estimator of $\bb$ as
\begin{equation}\label{eq:EstLASSO}
\wh\bb=\argmin_{\bb\in\mR^d}\left\{\frac{1}{n}\sumi Q(Y_i,\X_i\tt\bb)+h_n\|\bb\|_1\right\},
\end{equation}
where $Q(y,\eta)$ is a general criterion function, $h_n>0$ is the tuning parameter and $\|\cdot\|_1$ is the $L_1$ norm of a vector. 

\begin{example}[Generalized linear model]\label{example:GLM}
Generalized linear model (GLM)  \citep{Mccullagh:Nelder:1989} is one of the most popular models for analyzing the non-normal/discrete data. For a working GLM, let $q(\eta)$ be the natural parameter corresponding to the linear predictor $\eta$, and let $b(\eta)$ be the cumulant function evaluated at $q(\eta)$, we take $Q(y,\eta)=-\{yq(\eta)-b(\eta)\}$. This framework covers a large family of commonly used regression models. For example, when linear model is considered, one can take $q(\eta)=\eta$ and $b(\eta)=\eta^2/2$. When $y\in \{0,1\}$, one can take $q(\eta) = \log[\Phi(\eta)/\{1-\Phi(\eta)\}]$ (or $q(\eta)=\eta$) and
$b(\eta)=-\log\{1-\Phi(\eta)\}$
(or $b(\eta)=\log(1+e^\eta)$) for a probit (or logistic) regression, where $\Phi(\cdot)$ is the probability distribution function of standard normal distribution. Further more, when $y\in\{0,1,2,\ldots\}$, we can take $q(\eta)=\eta$ and $b(\eta) = e^\eta$ for a Poisson regression.
\end{example}

Under model misspecification, it is in general not possible to expect that $\wh\bb$ can converge to the \lq\lq true value\rq\rq\ (which may not exist), and we need to find an appropriate way to define its limiting value, i.e., the quasi-true value. In the domain of low dimensional data, the notion of quasi-true value has been studied extensively in the literature. For example, \cite{White:1982} studied the definition of quasi-true value in the framework of maximum likelihood estimation, where the quasi-true value is defined as the value that minimizes the Kullback-Leibler divergence between the true model and working model. Following the same line, the notion of quasi-true value has also been studied in fixed-dimensional generalized linear models \citep{Lv:Liu:2014}, divergent-dimensional generalized linear models \citep{Demirkaya:etal:2022} and generalized linear mixed models \citep{Yu:Zhang:Yau:2018}, respectively. However, in these aforementioned studies, the dimension of unknown parameter, say $d$, is typically smaller than the sample size $n$. In fact, the major challenge in ultra-high dimensional data is that the sample linear predictors alone do not identify $\bb$ when $d>n$. Besides, the $L_1$-penalty in \eqref{eq:EstLASSO} encourages sparse estimators and thus we also expect that the quasi-true value also achieve certain level of sparsity. These discussions motivates the following penalized quasi-true value.

\begin{Def}[Definition for quasi-true value in high-dimensional situation]\label{def:quasitrue}
Given $h_n$, the quasi-true value for the estimator defined in \eqref{eq:EstLASSO} is
\begin{equation*}
\bb^\ast=\argmin_{\bb\in\mR^d}\left\{\frac{1}{n}\sumi \E\{Q(Y_i,\X_i\tt\bb)\}+\frac{\rho h_n}{2}\|\bb\|_1\right\},
\end{equation*}
where $0\le\rho<1$ serves as an additional term for \emph{slightly} adjusting the effect of $L_1$-penalty without affecting the rate of $h_n$.
\end{Def}
Definition \ref{def:quasitrue} provides a population level target that has sparsity guarantee (more detailed discussions regarding its sparsity will be provided in Remark \ref{remark:df} below) for studying $\wh\bb$ under model misspecification. In fact, the sparsity of $\bb^\ast$ plays an important role in the development of theoretical properties of penalized $M$-estimation and it is a common practice to impose sparsity directly \citep{Chetverikov:Sorensen:2025}. However, it is in general difficult to verify this assumption in the presence of misspecification, if not impossible.
To the best of our knowledge, the framework consider in Definition \ref{def:quasitrue} has never been considered in the literature. The constant $\rho$ poses a mild adjustment on $h_n$ without adjust its rate and accommodates the effect of high dimensionality and misspecification. 
In fact, when $d<n$, we can set $\rho=0$ and Definition \ref{def:quasitrue} can then be reduced to the low-dimensional situation considered in \citet{Demirkaya:etal:2022}.
Besides, when the model is correctly specified in the exact sense (i.e., there exists a $\bb_0\in\mR^{d}$ such that $\X_i\tt\bb_0=\eta_{0i}$ almost surely for all $1\le i\le n$) and in this case $\bb^\ast$ reduces to the true value $\bb_0$. We can set $\rho=0$ and impose sparsity assumption on $\bb_0$ directly.
Write $\psi(y,\eta)=\partial Q(y,\eta)/\partial\eta$ and $\dot\psi(y,\eta)=\partial^2Q(y,\eta)/\partial\eta^2$.
When the mathematical expectation and differentiation can be  interchanged, $\bb^\ast$ satisfies $\|n^{-1}\sumi\E\{\X_i\psi(Y_i,\X_i\tt\bb^\ast)\}\|_\infty\le\rho h_n/2$. This score constraint is analogous to that used in the Dantzig selector \citep{Bickel:Ritov:Tsybakov:2009} for correctly specified models.

Now we are equipped to establish the non-asymptotic convergence rate for $\wh\bb$ and we need the following assumptions.
\begin{assumption}[Assumption regarding the criterion function]\label{assump:Q}
$Q(y,\eta)$ is twice continuously differentiable and strictly convex with respect to $\eta$.
\end{assumption}
Assumption \ref{assump:Q} imposes some basic assumption on the criterion function. Many commonly used criterion functions satisfy this condition (e.g., those considered in Example \ref{example:GLM}).
In addition, let $z_{\psi,ij}=x_{ij}\psi(Y_i,\X_i\tt\bb^\ast)-\E\{x_{ij}\psi(Y_i,\X_i\tt\bb^\ast)\}$, where $x_{ij}$ is the $j$-th entry of $\X_i$.  We need the following moment condition.
\begin{assumption}[Assumption regarding the concentration behavior of $z_{\psi,ij}$]\label{assump:concen:psi}
There exists a positive constant $c_\psi$ such that $\max_{1\le i\le n,\,1\le j\le d}\E|z_{\psi,ij}|^r\le r!c_\psi^{r-1}$ for $r\ge2$.
\end{assumption}{Assumption \ref{assump:concen:psi} is Bernstein's growth of moments condition \citep[Corollary 5.2]{Zhang:Chen:2021}. It restricts the tail behavior of $z_{\psi,ij}$ and bounds fluctuations of $n^{-1}\sum_{i=1}^n z_{\psi,ij}$ uniformly over $1\le j\le d$. In fact, in Example \ref{example:GLM}, Assumption \ref{assump:concen:psi} is satisfied for logistic regression  when $x_{ij}$ have uniformly bounded sub-exponential norms, since $|\psi(y,\eta)|\le1$. For $Q(y,\eta)=-(y\eta - \eta^2/2)$, Assumption \ref{assump:concen:psi} is also satisfied when $Y_i$ and $x_{ij}$ have uniformly bounded sub-Gaussian norms and $\|\bb^\ast\|_1=O(1)$.}

Following \cite{Bickel:Ritov:Tsybakov:2009}, we impose the following assumption about the restricted eigenvalue and define a cone corresponding to $\calS^\ast=\{j:\beta_j^\ast\ne0\}$ as $C(\gamma,\calS^\ast)=\{\u\in \mR^d:\|\u_{[\calS^{\ast c}]}\|_1\le\gamma\|\u_{[\calS^\ast]}\|_1\}$, where $\u_{[A]}$ and $\u_{[A^c]}$ are subvectors that extract the entries of $\u$ in a general set of subindices $A$ and its complement, respectively.
\begin{assumption}[Restricted eigenvalue assumption]\label{assump:restrict:eigen}
There is a fixed constant $c_R>0$ and a deterministic sequence $r_n>0$ such that the following bound holds with probability at least $1-\pi_{R,n}$, \begin{equation*}
\inf_{\substack{\|\bb-\bb^\ast\|_1\le r_n\\
\u\in C\{(3+\rho)/(1-\rho),\calS^\ast\}\setminus\{\0\}}}
\frac{\u\tt\X\tt\diag\{\dot\psi(Y_i,\X_i\tt\bb)\}\X\u}{2n\|\u\|_2^2}
\ge c_R,
\end{equation*}
where $0\le \pi_{R,n}<1$.
\end{assumption}
Assumption \ref{assump:restrict:eigen} bounds the curvature of $n^{-1}\sum_{i=1}^n Q(Y_i,\X_i\tt\bb)$ from below along a nonzero $\u$ in the conic set $  C\{(3+\rho)/(1-\rho),\calS^\ast\}$, uniformly over $\|\bb-\bb^\ast\|_1\le r_n$. Restricting the curvature requirement to the cone permits $d>n$ and singular $\X\tt\X$. The formulation follows the restricted-eigenvalue approach of \citet[Section 3]{Bickel:Ritov:Tsybakov:2009} and is mild in general. For example, when $Q(y,\eta)=-(y\eta - \eta^2/2)$, $\dot\psi(y,\eta)=1$ and Assumption \ref{assump:restrict:eigen} reduces to the commonly used restricted lower eigenvalue bound for $\X\tt\X/n$ \citep{Bickel:Ritov:Tsybakov:2009}. Moreover, in more general situation, Assumption \ref{assump:restrict:eigen} is typically satisfied for a suitable $c_R>0$ when $\X\tt\X/n$ has a positive restricted lower eigenvalue bound on the cone and $\dot\psi(y,\eta)$ is uniformly bounded away from zero over $\|\bb-\bb^\ast\|_1\le r_n$, on an event with probability at least $1-\pi_{R,n}$. Then, we have the following result.
\begin{theorem}[Convergence rate of $\LASSO$ estimator under model misspecification]\label{thm:convg:rate}
Under Assumptions \ref{assump:Q}, \ref{assump:concen:psi} and \ref{assump:restrict:eigen}, if $0<h_n\le1$ and $sh_n/\{c_R(1-\rho)\}<r_n$, then the $\LASSO$ estimator $\wh\bb$ defined in \eqref{eq:EstLASSO} satisfies
\bse
P\left(\|\wh\bb-\bb^\ast\|_1\le\frac{s h_n}{c_R(1-\rho)}\right)
&\ge 1-\pi_{R,n}-2\exp\left[\log(d)\left\{1-\frac{nh_n^2}{20c_\psi\log(d)}\right\}\right]
\ese
and
\bse
P\left(\|\wh\bb-\bb^\ast\|_2\le\frac{(3+\rho)s^{1/2}h_n}{4c_R}\right)
&\ge 1-\pi_{R,n}-2\exp\left[\log(d)\left\{1-\frac{nh_n^2}{20c_\psi\log(d)}\right\}\right],
\ese
for each $0\le\rho<1$, where $s=\#(\calS^\ast)$ is the cardinality of $\calS^\ast$.
\end{theorem}
The proof is provided in Appendix~\ref{app:proof:theorem1}.
Theorem \ref{thm:convg:rate} bounds $\|\wh\bb-\bb^\ast\|_1$ and $\|\wh\bb-\bb^\ast\|_2$ with tail probabilities tend to zero if $\pi_{R,n}\to0$ (as $n\to\infty$) and $nh_n^2/(20c_\psi)>\log( d) $. 
Recall that the constant $0\le\rho<1$. If we take $h_n\asymp\sqrt{\log (d)/n}$, the $L_1$ (or $L_2$) error bound becomes $O\{s\sqrt{\log (d)/n}\}$ (or $O\{\sqrt{s\log (d)/n}\}$). This echoes the theoretical findings in Theorem 7.2 of \cite{Bickel:Ritov:Tsybakov:2009} in linear models. Our Theorem \ref{thm:convg:rate} is established under a much larger class of criterion functions and allows the working model to be misspecified.

\begin{remark}[Sparsity bound of the quasi-true value]\label{remark:df}
The upper bound of $\|\wh\bb-\bb^\ast\|_1$ established in Theorem \ref{thm:convg:rate} is closely related to the number of non-zero elements in $\calS^\ast$. In fact, we can provide a specific expression for this sparsity bound under certain regularity conditions. To see this, consider a simplified situation in which the samples $\{(Y_i,\X_i)\}_{i=1}^n$ are generated independently from the same distribution and $\E(\X_1)=\0$. Then, the Karush--Kuhn-Tucker (KKT) condition corresponding to $\bb^\ast$ reduces to $\E\{\X_1\psi(Y_1,\X_1\tt\bb^\ast)\}=-\rho h_n\bgam/2$, where $\bgam=(\gamma_1,\ldots,\gamma_d)\tt$, with $\gamma_j=\sgn(\beta_j^\ast)$ for $j\in\calS^\ast$ and $\gamma_j\in[-1,1]$ for $j\notin\calS^\ast$. Then, a first-order Taylor expansion of $\psi(Y_1,\X_1\tt\bb^\ast)$ around $\0$ leads to
\begin{equation*}
\E\left\{\X_{1,[\calS^\ast]}\X_{1,[\calS^\ast]}\tt
\dot\psi(Y_1,\X_1\tt\wt\bb_0)\right\}\bb^\ast_{[\calS^\ast]}
=-\E\{\X_{1,[\calS^\ast]}\psi(Y_1,0)\}
-\frac{\rho h_n}{2}\bgam_{[\calS^\ast]},
\end{equation*}
where $\wt\bb_0$ lies between $\bb^\ast$ and $\0$ and may depend on $(\X_1,Y_1)$. If we impose a sparse Riesz-type condition in the form of $\lambda_{\min}\left[
\E\left\{\X_{1,[\calS^\ast]}\X_{1,[\calS^\ast]}\tt
\dot\psi(Y_1,\X_1\tt\wt\bb_0)\right\}\right]\ge c_\Riz>0$
(as in \citealp{Zhang:Huang:2008}), then
\begin{align*}
\|\bb^\ast_{[\calS^\ast]}\|
\le\frac{h_n\sqrt{s}}{2c_\Riz}
+\frac{\|\E\{\X_{1,[\calS^\ast]}\psi(Y_1,0)\}\|}{c_\Riz}
=\frac{h_n\sqrt{s}}{2c_\Riz}
+\frac{\{\sum_{j\in\calS^\ast}[\E\{X_{1j}\psi(Y_1,0)\}]^2\}^{1/2}}{c_\Riz}.
\end{align*}
Assume further that the minimum signal strength in $\bb^\ast_{[\calS^\ast]}$ is bounded from below by $c_{0,\beta}$, which is strictly larger than $h_n/(2c_\Riz)$. We have
\begin{equation*}
s^{1/2}c_{0,\beta}\le\|\bb^\ast_{[\calS^\ast]}\|
\le\frac{h_n\sqrt{s}}{2c_\Riz}
+\frac{\{\sum_{j\in\calS^\ast}[\E\{X_{1j}\psi(Y_1,0)\}]^2\}^{1/2}}{c_\Riz},
\end{equation*}
which yields
\begin{equation*}
s\le\frac{4\sum_{j\in\calS^\ast}[\E\{X_{1j}\psi(Y_1,0)\}]^2}
{(2c_{0,\beta}c_\Riz-h_n)^2}
=\frac{4\sum_{j\in\calS^\ast}\cov\{X_{1j},\psi(Y_1,0)\}^2}
{(2c_{0,\beta}c_\Riz-h_n)^2},
\end{equation*}
if $\E|\psi(Y_1,0)|<\infty$.
This result indicates that if $X_{1j}$ is uncorrelated with $\E\{\psi(Y_1,0)\mid\calX_1\}$, it contributes nothing to the upper bound of $s$. More specifically, under the GLM considered in Example \ref{example:GLM} with canonical link, we have
\begin{equation*}
s\le\frac{4\sum_{j\in\calS^\ast}\cov\{X_{1j},\E(Y_1\mid\calX_1)\}^2}
{(2c_{0,\beta}c_\Riz-h_n)^2}.
\end{equation*}
\end{remark}
We next develop a model averaging method for high-dimensional regression based on multiple candidate models and study its theoretical properties.

\subsection{High-dimensional model averaging through $\LASSO$}
\label{subsec:LASSO:MA}
We consider the high-dimensional model averaging through $\LASSO$. Suppose that we have a set of $M$ candidate models. The tuning parameter $h_{m,n}>0$ is prefixed for each candidate model. Under the $m$-th working model, $\eta_i$ is assumed to have the form $\eta_{m,i}=\X_{m,i}\tt\bb_m=\X_i\tt\bb_\m$, where $\X_{m,i}$ is a $d_m$-dimensional subvector of $\X_i$, $\bb_m$ is the corresponding $d_m$-dimensional vector of parameters and $\bb_\m\in\mR^d$ is a $d$-dimensional extended version of $\bb_m$, with some of its elements being restricted as zero.  $\bb_m$ is estimated by minimizing the following criterion function
\bse
\wh\bb_m=\argmin_{\bb_m\in\mR^{d_m}}\left\{\frac{1}{n}\sumi Q(Y_i,\X_{m,i}\tt\bb_m) + h_{m,n}\|\bb_m\|_1\right\}.
\ese
The quasi-true value under the $m$-th candidate model is analogously defined by
\bse
\bb_m^\ast=\argmin_{\bb_m\in\mR^{d_m}}\left\{\frac{1}{n}\sumi \E\{Q(Y_i,\X_{m,i}\tt\bb_m)\} + \frac{\rho h_{m,n}}{2}\|\bb_m\|_1\right\}.
\ese
Then, we can design the model averaging estimator $$\wh\bb(\w)=\summ w_m\wh\bb_\m ,$$ where $\w=(w_1,\ldots,w_M)\tt\in\calW=\{\w\in[0,1]^M: \sum_{m=1}^Mw_m=1\}$. The resulting predictor of $\eta_i$ is
\bse
\wh\eta_i(\w)=\X_i\tt\summ w_m\wh\bb_\m=\X_i\tt\wh\bb(\w).
\ese
Now, it remains to determine the appropriate $\w$. To this end, define the following loss function
\begin{equation*}
L_n(\w)=\sum_{i=1}^n\E_{Y_i^0\mid\calX_i}
\left[\calD\{Y_i^0,\X_i\tt\wh\bb(\w)\}\right]
-\sum_{i=1}^n\E_{Y_i\mid\calX_i}\{\calD(Y_i,\eta_{0i})\},
\end{equation*}
where $\E_{Y_i^0\mid\calX_i}(\cdot)$ is taken with respect to an independent copy $Y_i^0$ of $Y_i$ conditional on $\calX_i$ and $\calD(\cdot,\cdot)$ is a general measure of divergence, which satisfies $\E_{Y_i\mid\calX_i}\{\calD(Y_i,\eta)-\calD(Y_i,\eta_{0i})\}\ge0$. The second term of $L_n(\w)$ is irrelevant to $\w$ and serves as a normalizer.
\begin{remark}\label{rk:loss}
In the data analysis task considered in Example \ref{example:GLM}, it is convenient to choose $\calD(y,\eta) = Q(y,\eta)$. Then, $\E_{Y_i^0\mid\calX_i}
\left[\calD\{Y_i^0,\X_i\tt\wh\bb(\w)\}\right]-\E_{Y_i\mid\calX_i}\{\calD(Y_i,\eta_{0i})\}
$ becomes a conditional Kullback-Leibler divergence type loss. $\calD(y,\eta) $ and $ Q(y,\eta)$ can also be different. For example, when $Y_i$'s are continuously distributed, to develop a model averaging method for high-dimensional quantile regression, one can set $Q(y,\eta)$ as the computationally attractive smoothed check function \citep{Fernandes:Guerre:Horta:2021} and take $\calD(y,\eta)$ as the conventional check function for convenience. In this case, $\calD(Y_i,\eta_{0i})\equiv0$.
\end{remark}

Note that the second term in $L_n(\w)$ is free of $\w$.
We propose to determine $\w$ by minimizing the following weight choice criterion,
\be
\calC_n(\w)=\sumi \calD\{Y_i,\X_i\tt\wh\bb(\w)\} +\phi_n\dfv\tt\w,\label{eq:Cw}
\ee
where $\phi_n$ is a predetermined parameter, $\dfv=(\df_1,\ldots,\df_M)\tt$  and $\df_m$ is the degrees-of-freedom, which is defined as the number of nonzero components in $\wh\bb_m$, i.e., $\df_m=\#\{j:\wh\beta_{m,j}\ne0\}$. For the connection between support size and degrees-of-freedom in Gaussian linear regression, see \citet{Zou:etal:2007} for more details.
Let $\wh\w = \argmin_{\w\in\calW} \calC_n(\w)$. The feasible model averaging estimator through $\LASSO$ is
$\wh\bb(\wh\w)=\summ \wh w_m\wh\bb_\m$, with predictor $\wh\eta_i(\wh\w)=\X_i\tt\wh\bb(\wh\w)$.

To build theoretical results for model averaging estimators, we impose the following uniform versions of Assumptions \ref{assump:concen:psi} and \ref{assump:restrict:eigen}. Throughout the remaining part of the study, all constants below are independent of $n$, $d$ and $M$.
Denote $z_{m,ij}=x_{m,ij}\psi(Y_i,\X_{m,i}\tt\bb_m^\ast)-\E\{x_{m,ij}\psi(Y_i,\X_{m,i}\tt\bb_m^\ast)\}$, where $x_{m,ij}$ is the $j$-th entry of $\X_{m,i}$.
\begin{assumptionprime}
\label{assump:ma:score}
There exists a positive constant $c_\psi$ such that, for every integer $r\ge2$, $\max_{1\le m\le M,\,1\le i\le n,\,1\le j\le d_m}\E|z_{m,ij}|^r\le r!c_\psi^{r-1}$.
\end{assumptionprime}

For each $m$, let $\calS_m^\ast=\{j:\beta_{m,j}^\ast\ne0\}$, $s_m=\#(\calS_m^\ast)$ and $C(\gamma,\calS_m^\ast)=\{\u\in \mR^{d_m}:\|\u_{[\calS_m^{\ast c}]}\|_1\le\gamma\|\u_{[\calS_m^\ast]}\|_1\}$.
Let $\X_m$ be the $n\times d_m$ covariate matrix with $i$-th row $\X_{m,i}\tt$.
\begin{assumptionprime}\label{assump:ma:re}
There is a fixed constant $c_R>0$, a deterministic sequence $r_n>0$ and an event $\mathcal E_{R,n}$, such that $P(\mathcal E_{R,n}^c)\le\pi_{R,n}$ and the following bound holds on $\mathcal E_{R,n}$.
\begin{equation*}
\min_{1\le m\le M}
\inf_{\substack{{\|\bb_m-\bb_m^\ast\|_1\le r_n}\\
\u\in C\{(3+\rho)/(1-\rho),\calS_m^\ast\}\setminus\{\0\}}}
\frac{\u\tt\X_m\tt\operatorname{diag}\{\dot\psi(Y_i,\X_{m,i}\tt\bb_m)\}\X_m\u}
{2n\|\u\|_2^2}\ge c_R.
\end{equation*}
\end{assumptionprime}
Assumption \ref{assump:ma:re} requires the local restricted-eigenvalue bounds to hold uniformly for all $m$, on $\mathcal E_{R,n}$. For example, Assumption \ref{assump:ma:re} is satisfied for a suitable $c_R>0$ when $\X_m\tt\X_m/n$ have a common positive restricted lower eigenvalue bound on $C\{(3+\rho)/(1-\rho),\calS_m^\ast\}$ and $\dot\psi(Y_i,\X_{m,i}\tt\bb_m)\}$ has a uniform positive lower bound over $\|\bb_m-\bb_m^\ast\|_1\le r_n$ for all $m$, on $\mathcal E_{R,n}$.

Let $s_M^\ast=\max_{1\le m\le M}s_m$ and $h_M^\ast=\max_{1\le m\le M}h_{m,n}$. We then have the following direct result.
\begin{corollary}\label{cor:ma:fit}
Under Assumptions \ref{assump:Q}, \ref{assump:ma:score} and \ref{assump:ma:re}, if $0<h_{m,n}\le1$ and $s_mh_{m,n}/\{c_R(1-\rho)\}<r_n$ for each $1\le m\le M$, then
\bse
P\left(\max_{1\le m\le M}\|\wh\bb_m-\bb_m^\ast\|_1\le\frac{s_M^\ast h_M^\ast}{c_R(1-\rho)}\right)
\ge 1-\pi_{R,n}-2\sum_{m=1}^M\exp\left[\log(d_m)\left\{1-\frac{nh_{m,n}^2}{20c_\psi\log(d_m)}  \right\}\right]
\ese
and
\bse
 P\left(\max_{1\le m\le M}\|\wh\bb_m-\bb_m^\ast\|_2\le\frac{(3+\rho)\sqrt{s_M^\ast}h_M^\ast}{4c_R}\right) \ge 1-\pi_{R,n}-2\sum_{m=1}^M \exp\left[\log(d_m)\left\{1-\frac{nh_{m,n}^2}{20c_\psi\log(d_m)}  \right\}\right] .
\ese
\end{corollary}
The proof of the corollary is provided in Appendix~\ref{app:proof:candidates} and this provides a uniform guarantee for the convergence of $\LASSO$ estimators under all the candidate models. 
In particular, if we take
\[
h_{m,n}=\frac{\{(1+\tau_0)20c_\psi\}^{1/2}\log^{1/2}(d_m)}{n^{1/2}}
\]
for some $\tau_0>0$ and $n\ge(1+\tau_0)20c_\psi\log(d_M^\ast)$ (i.e., ${0<}h_{m,n}\le1$), with $d_M^\ast=\max_{1\le m\le M}d_m$, $d_{\ast M}\ge2$ and $s_mh_{m,n}/\{c_R(1-\rho)\}<r_n$ for each $1\le m\le M$, we have
\begin{align*}
&P\left(\max_{1\le m\le M}\|\wh\bb_m-\bb_m^\ast\|_1
\le{\frac{\{20c_\psi(1+\tau_0)\}^{1/2}s_M^\ast\log^{1/2}(d_M^\ast)}{c_R(1-\rho)n^{1/2}}}\right)\\
&\quad\ge1{-\pi_{R,n}}-2\sum_{m=1}^M
\exp\left[\log(d_m)\left\{1-\frac{(1+\tau_0)20c_\psi\log(d_m)}{20c_\psi\log(d_m)}\right\}\right]\\
&\quad=1{-\pi_{R,n}}-2\sum_{m=1}^M\frac{1}{d_m^{\tau_0}}\\
&\quad\ge1{-\pi_{R,n}}-\frac{2M}{d_{\ast M}^{\tau_0}},
\end{align*}
where $d_{\ast M}=\min_{1\le m\le M}d_m$.

We also define the conditional expected loss at the averaged quasi-true value as
\[
L_n^\ast(\w)=\sum_{i=1}^n \E_{Y_i^0\mid\calX_i}
\left[\calD\{Y_i^0,\X_i\tt\bb^\ast(\w)\}\right]
-\sum_{i=1}^n\E_{Y_i\mid\calX_i}\{\calD(Y_i,\eta_{0i})\},
\]
where $\bb^\ast(\w)=\sum_{m=1}^M w_m\bb_{(m)}^\ast$. Let $\calC_n^0(\w)=\calC_n(\w)-\sum_{i=1}^n\E_{Y_i\mid\calX_i}\{\calD(Y_i,\eta_{0i})\}$. Since the subtracted term is independent of $\w$, the selected weight $\wh\w$ also minimizes $\calC_n^0(\w)$ over $\calW$.
We need some further assumptions.

Denote
\begin{align*}
z_{D,i}(\w)&=\calD \{Y_i,\X_i\tt\bb^\ast(\w)\}-\E_{Y_i\mid\calX_i}\big[\calD \{Y_i,\X_i\tt\bb^\ast(\w)\}\big].
\end{align*}
Let $v_M^\ast=\max_{1\le m\le M}\|\bb_m^\ast\|_1$.
\begin{assumption}\label{assump:ma:loss}
(i)  For a fixed $c_D>0$,
$\sup_{\w\in\calW}\max_{1\le i\le n}\E|z_{D,i}(\w)|^r\le r!c_D^{r-1}$ for every integer $r\ge2$.
(ii) For a fixed $L\ge0$, for each $\eta$ and $\eta'$ satisfying $|\eta|,|\eta'|\le(v_M^\ast+r_n)\|\X_i\|_\infty$,
$|\calD(Y_i,\eta)-\calD(Y_i,\eta^\prime)|
\le\{H(Y_i)+L(|\eta|+|\eta^\prime|)\}|\eta-\eta^\prime|$,
where $H(\cdot)$ is nonnegative and irrelevant to $\eta$ or $\eta^\prime$, and satisfies $\max_{1\le i\le n}\E\{ H(Y_i)\}\le c_H$ and $\max_{1\le i\le n}\E|z_{H,i}|^r\le r!c_H^{r-1}$ for every integer $r\ge2$, with $z_{H,i}=H(Y_i)-\E \{H(Y_i)\}$ and $c_H$ a positive constant.
(iii) The $x_{ij}$'s are sub-Gaussian with variance proxy $\sigma_X^2$ in the sense that $P(|x_{ij}|>t)\le2\exp\{-t^2/(2\sigma_X^2)\}$ for every $1\le i\le n$, $1\le j\le d$ and $t>0$, without an independence assumption among coordinates.
\end{assumption}
Assumption \ref{assump:ma:loss}(i) imposes a uniform Bernstein's moment condition. Part (ii) controls loss increments on the coefficient ball of radius $v_M^\ast+r_n$ and can be viewed as a variant of stochastic equicontinuity assumption \citep{Newey:1991,Yu:Zhang:Liang:2025}, which allows non-smooth $\calD(\cdot,\eta)$. Part (iii) controls the covariate tails. For example, Assumption \ref{assump:ma:loss} is satisfied for $\calD(y,\eta)=-(\eta y-\eta^2/2)$ when $v_M^\ast=O(1)$ and $Y_i$ and $x_{ij}$ have uniformly bounded sub-Gaussian norms, where $H(y)=|y|$ and $L=1/2$.

The degrees-of-freedom vector $\dfv$ plays an important role in the weight choice criterion defined in \eqref{eq:Cw} and the term $\phi_n\w\tt\dfv$ controls the model complexity of the prediction evaluate at $\w$. Essentially, the element of $\dfv$ is the number of non-zero elements in the $\LASSO$ estimator.
Thus it is necessary to assess its behavior. This inspires us to study the degrees-of-freedom under potential model misspecification. To this end, following \citet{Zhang:Huang:2008}, we also impose an assumption regarding a sparse Riesz-type upper bound on local Hessian submatrices. Denote $\X_{m,[A]}$ as the submatrix of $\X_m$ whose columns are selected from the set of indices $A$.
\begin{assumption}\label{assump:ma:upper}
There are a fixed positive constant $c_{\mathrm{SR}}$, positive integers $p_{m,\mathrm{SR}}>(3+\rho)^2c_{\mathrm{SR}}s_m/\{2c_R(1-\rho)^2\}$ for $1\le m\le M$, and a deterministic sequence $0\le\pi_{S,n}<1$ such that, with probability at least $1-\pi_{S,n}$, 
\bse
\sup_{\|\bb_m-\bb_m^\ast\|_1\le r_n}
\lambda_{\max}\left\{
\frac{\X_{m,[B_m]}\tt\operatorname{diag}\{\dot\psi(Y_i,\X_{m,i}\tt\bb_m)\}\X_{m,[B_m]}}{n}
\right\}\le c_{\mathrm{SR}},
\ese
holds uniformly for all $1\le m\le M$ and every nonempty set of subindices $B_m\subset\wh{\calS}_m=\{j:\wh\beta_{m,j}\ne0\}$ with $\#(B_m)=\min( p_{m,\mathrm{SR}},\df_m)$.
\end{assumption}
Assumption \ref{assump:ma:upper} controls the spectral norm of the Hessian matrices on selected subsets of each fitted support. It is satisfied, for suitable constants and sufficiently large $n$, when the observations are identically distributed, $\|\X_i\|_\infty\le K$ almost surely, $\lambda_{\max}\{\E(\X_i\X_i\tt)\}=O(1)$, $\max_{1\le m\le M}p_{m,\mathrm{SR}}=O(1+s_M^\ast)$, $(1+s_M^\ast)^2\log(2ndM)=o(n)$ and $\dot\psi(y,\eta)$ is uniformly bounded over $|\eta|\le K(v_M^\ast+r_n)$ and all possible $y$.

We have the following result.
\begin{lemma}\label{lem:ma:fit}
Under Assumptions \ref{assump:Q}, \ref{assump:ma:score}, \ref{assump:ma:re} and \ref{assump:ma:upper}, if $0<h_{m,n}\le1$ and $s_mh_{m,n}/\{c_R(1-\rho)\}<r_n$ for each $1\le m\le M$, then
\begin{equation*}
P\left(\bigcap_{m=1}^M\{\df_m\le c_{\mathrm{SR}}^\ast s_M^\ast\}\right)
\ge 1-2\sum_{m=1}^M \exp\left[\log(d_m)\left\{1-\frac{nh_{m,n}^2}{20c_\psi\log(d_m)}\right\}\right]
-\pi_{R,n}-\pi_{S,n},
\end{equation*}
where $c_{\mathrm{SR}}^\ast=(3+\rho)^2c_{\mathrm{SR}}/\{2c_R(1-\rho)^2\}$.
\end{lemma}
The proof of the lemma is provided in Appendix~\ref{app:proof:ma:fit}. Lemma \ref{lem:ma:fit} provides a lower bound for the probability that $\df_M^\ast=\max_{1\le m\le M}\df_m$ is dominated by $s_M^\ast$ up to a constant. 
Now we establish the non-asymptotic optimality in terms of the relative loss. Let $\xi_n=\inf_{\w\in\calW}L_n(\w)$. We need the following additional assumption.
\begin{assumption}[Assumption regarding the lower bound of $\xi_n$]\label{assump:loss:denominator}
There exist deterministic sequences $c_n>0$ and $0\le\delta_{1,n}<1$ such that $P\left( {\xi_n}/{n}\ge c_n\right)\ge1-\delta_{1,n}$.
\end{assumption}
Assumption \ref{assump:loss:denominator} is satisfied for all sufficiently large $n$, with $c_n=c_\ast/2$ and $\delta_{1,n}\to0$, whenever $\xi_n/n\xrightarrow{P}c_\ast>0$. In fact, in Example \ref{example:GLM}, if the conditional Kullback-Leibler divergence type loss is employed, under mild conditions, it can be verified that $n^{-1} L_n(\w)\ge n^{-1}\sum_{i=1}^n\{\wh\eta_i(\w)-\eta_{0i}\}^2/c_0$ with high probability for some positive constant $c_0$ (see \cite{yang:2004,Rigollet:2012} for more details)  and a strictly positive probability limit of the minimum average squared prediction error therefore suffices. Let $\eta_i^\ast(\w)=\X_i^\top\bb^\ast(\w)$. We have the following decomposition:
  \[
\frac{1}{n}\sum_{i=1}^n\{\widehat\eta_i(\mathbf w)-\eta_{0i}\}^2
\ge
\frac{1}{2n}\inf_{\w\in\calW}
\sum_{i=1}^n\{\eta_i^\ast(\w)-\eta_{0i}\}^2
-
\frac{1}{n}\sup_{\w\in\calW}
\sum_{i=1}^n\{\widehat\eta_i(\w)-\eta_i^\ast(\w)\}^2.
\]
By Corollary~\ref{cor:ma:fit} and Assumption~\ref{assump:ma:loss}(iii), the second term on the right-hand side is of order $o_P(1)$ if the probability lower bound in Corollary~\ref{cor:ma:fit} tends to one and $s_M^\ast h_M^\ast\sqrt{\log(nd)}=o(1)$.
For the first term on the right-hand side, suppose that, for some $a>0$ and all sufficiently large $n$, $\inf_{\w\in\calW}\frac1n\sum_{i=1}^n
\E\!\left[\{\eta_i^\ast(\w)-\eta_{0i}\}^2\right]\ge a$, which is typically the case is all the candidate models are misspecified in the exact sense \citep{Yu:Zhang:Liang:2025}. If the sample mean squared errors converge uniformly to their expectations, the first term is at least $a/4$ with probability tending to one. In this case, Assumption~\ref{assump:loss:denominator} holds with $c_n=c>0$ and $\delta_{1,n}\to0$.

\begin{theorem}[Non-asymptotic bound for relative prediction loss]\label{thm:loss:ubd}
Under Assumptions \ref{assump:Q}, \ref{assump:ma:score}, \ref{assump:ma:re} and \ref{assump:ma:loss}--\ref{assump:loss:denominator}, suppose $0<h_{m,n}\le1$ and $s_mh_{m,n}/\{c_R(1-\rho)\}<r_n$ for $1\le m\le M$. For every $n\ge2$, $t>0$ and $C_1>0$, suppose also that
\begin{equation}
\max_{1\le m\le M} s_m h_{m,n}
\le\frac{c_R(1-\rho)c_n}
{4t\sqrt{\log(nd)}\left\{c_H+C_1\sqrt{\frac{M\log (n)}{n}}+2L(v_M^\ast+r_n)t\sqrt{\log(nd)}\right\}},\label{eq:relative-loss-cand-condition}
\end{equation}
and
\begin{align}
\sqrt n
&>\frac2{c_n}\Biggl[2v_M^\ast t\sqrt{\log(nd)}
\left\{c_H+C_1\sqrt{\frac{M\log (n)}{n}}+2Lv_M^\ast t\sqrt{\log(nd)}\right\}\notag\\
&\qquad+C_1\sqrt{M\log (n)}
+\frac{c_{\mathrm{SR}}^\ast\phi_ns_M^\ast}{\sqrt n}\Biggr].\label{eq:relative-loss-weight-condition}
\end{align}
Then
\be
P\left(0\le\frac{L_n(\wh\w)}{\inf_{\w\in\calW}L_n(\w)}-1\le \frac{2\Delta_n}{1-\Delta_n}\right)
\ge1-\delta_n -\delta_{1,n} ,\label{eq:opt}
\ee
where $\Delta_n=(\varepsilon_{n,\mathrm{cand}}+\varepsilon_{n,\mathrm{weight}})/c_n$, with
\bse
\varepsilon_{n,\cand}
&=\frac{2t\sqrt{\log(nd)}\max_{1\le m\le M}(s_mh_{m,n})}{c_R(1-\rho)}\left\{c_H+C_1\sqrt{\frac{M\log (n)}{n}}+2L(v_M^\ast+r_n)t\sqrt{\log(nd)}\right\},\ese
\bse
\varepsilon_{n,\weigh}
=\frac{2v_M^\ast t\sqrt{\log(nd)}}{\sqrt n}
\left\{c_H+C_1\sqrt{\frac{M\log (n)}{n}}+2Lv_M^\ast t\sqrt{\log(nd)}\right\}
+C_1\sqrt{\frac{M\log (n)}{n}} +\frac{c_{\mathrm{SR}}^\ast \phi_n s_M^\ast}{n}
\ese
and
\bse
\delta_n
&=&\pi_{R,n}+\pi_{S,n}+2\sum_{m=1}^M \exp\left[\log(d_m)\left\{1 -\frac{nh_{m,n}^2}{20c_\psi\log(d_m)}\right\}\right]
+2\exp\left\{\log(nd)\left(1-\frac{t^2}{2\sigma_X^2}\right)\right\}\notag\\
&&+4\exp\left\{-\frac{C_1^2M\log( n)}{c_H\bigl(4+2C_1\sqrt{\frac{M\log (n)}{n}}\bigr)}\right\}
+2\exp\left(\log(J_n)\left[1-\frac{C_1^2M\log (n)}{c_D\log(J_n)\left\{4+2C_1\sqrt{\frac{M\log( n)}{n}}\right\}}\right]\right),\n
\ese
with $J_n = (1+2\sqrt n)^M$.
\end{theorem}
The proof of this theorem is provided in Appendix~\ref{app:proof:relative-loss}.  Theorem \ref{thm:loss:ubd} provides a non-asymptotic bound for the difference between the relative loss and its optimal value $1$ that holds with high probability. Unlike the notion of asymptotic optimality established in the literature \citep{hansen:2007,Wan:et:al:2010,Yu:Zhang:Liang:2025}, our result provides a theoretical guarantee under non-asymptotic or finite sample setting. Thus, we refer to the property established in \eqref{eq:opt} as \textit{non-asymptotic optimality}. Besides, the theorem also provides a decomposition of the error. Specifically, it is readily seen from the proof of Theorem \ref{thm:loss:ubd} that $\varepsilon_{n,\weigh}$ represents the error bound corresponding to the weighting scheme and $\varepsilon_{n,\cand}$ is the error bound corresponding to estimating all candidate models.
\begin{remark}
\label{rek:rloss}

To guarantee that $\delta_n+\delta_{1,n}\to0$ (as $n\to\infty$), one can simply take $h_{m,n}=7\sqrt{c_\psi}\log^{1/2}(d_m)/n^{1/2}$ for $1\le m\le M$. Choose $t^2>2\sigma_X^2$ and $C_1^2\ge\max(15c_D,9c_H)$, and suppose $d_{\ast M}\ge2$ and $n\ge C_1^2M\log (n)$. In this scenario,
\begin{align*}
\delta_n\le&\pi_{R,n}+\pi_{S,n}+2\sum_{m=1}^M d_m^{-29/20}
+2(nd)^{1-t^2/(2\sigma_X^2)}
+4n^{-3M/2}+2n^{-M/2}.
\end{align*}
Thus, $\delta_n+\delta_{1,n}\to0$ whenever $\pi_{R,n}+\pi_{S,n}+\delta_{1,n}+\sum_{m=1}^M d_m^{-29/20}\to0$. Under this configuration, we also have
\bse
\varepsilon_{n,\mathrm{weight}}
=O\left[\sqrt{\frac{M\log (n)}n}
+\frac{v_M^\ast}{\sqrt n}\left\{\sqrt{\log(nd)}+Lv_M^\ast\log(nd)\right\}
+\frac{|\phi_n|s_M^\ast}{n}\right]
\ese
and
\bse
\varepsilon_{n,\cand}
=O\left[\left\{\sqrt{\log(nd)}+L(v_M^\ast+r_n)\log(nd)\right\}
s_M^\ast\sqrt{\frac{\log(d_M^\ast)}n}\right].
\ese
\end{remark}

\subsection{Scaling law of model averaging}\label{subsec:L1:MA}
In Theorem \ref{thm:loss:ubd}, to ensure $\Delta_n\to0$ (as $n\to\infty$), it is required that $\varepsilon_{n,\mathrm{weight}}=o(c_n)$ and $\varepsilon_{n,\mathrm{cand}}=o(c_n)$.  As discussed in Remark \ref{rek:rloss} indicates that this typically excludes the situation where some candidate models are correctly specified in the exact sense (\cite{Flynn:Hurvich:Simonoff:2013} regard this as the ``true model world''). 
In this scenario, one typically has $\log(d)c_n^2\asymp n$ and it is in general impossible to achieve $\Delta_n\to0$.
These discussions inspire us to consider an important question: is it possible to achieve optimality in a certain sense in the ``true model world''? In Theorem \ref{thm:loss:ubd}, the research interest is on relative loss and this poses difficulties for the theoretical development when $\xi_n/n$ is small. To over come this difficulty, we now study the regret or excess risk, which is defined as
$
{R_n(\wh\w)}/n-\inf_{\w\in\calW}{R_n(\w)}/n$,
with $R_n(\w)=\E \{L_n(\w)\}$ being the risk function.  We will also establish the scaling law of the excess risk in terms of sample size, dimension of the covariates and number of candidate models considered.

Define the following limiting risk as $R_n^\ast(\w)=\E\{ L_n^\ast(\w)\}$ and
\begin{equation*}
z_{D,i}^{\ast}(\w)=\calD \{Y_i,\X_i\tt\bb^\ast(\w)\}
-\E\big[\calD \{Y_i,\X_i\tt\bb^\ast(\w)\}\big].
\end{equation*}
\begin{assumptionprime}\label{assump:ma:loss:prime}
(i)  For a fixed $c_D>0$,
$\sup_{\w\in\calW}\max_{1\le i\le n}\E|z_{D,i}^{\ast}(\w)|^r\le r!c_D^{r-1}$ for every integer $r\ge2$.
(ii) For a fixed $L\ge0$ and each $i$, almost surely for all $\eta,\eta'\in\mathbb R$,
$|\calD(Y_i,\eta)-\calD(Y_i,\eta')|
\le\{H(Y_i)+L(|\eta|+|\eta'|)\}|\eta-\eta'|$,
where $H(\cdot)$ is nonnegative and irrelevant to $\eta$ or $\eta'$, and satisfies $\max_{1\le i\le n}\E \{H(Y_i)\}\le c_H$ and $\max_{1\le i\le n}\E|z_{H,i}|^r\le r!c_H^{r-1}$ for every integer $r\ge2$, with $z_{H,i}=H(Y_i)-\E\{ H(Y_i)\}$ and $c_H$ a positive constant.
(iii) The $x_{ij}$'s are sub-Gaussian with variance proxy $\sigma_X^2$ in the sense that $P(|x_{ij}|>t)\le2\exp\{-t^2/(2\sigma_X^2)\}$ for every $1\le i\le n$, $1\le j\le d$ and $t>0$, without an independence assumption among coordinates.
\end{assumptionprime}

Assumption \ref{assump:ma:loss:prime} and \ref{assump:ma:loss} are identical except that the uniform Bernstein's moment condition is imposed on $z_{D,i}^\ast(\w)$ instead of $z_{D,i}(\w)$.
For the smoothness of the derivation we first introduce a useful lemma regarding the maximal inequality of sub-Gamma random variables in $l_r$-norm: $\E^{1/r}|x|^r$).
\begin{lemma}[Concentration for sub-Gamma random variables]\label{lem:Emax}
If $z_1,\ldots,z_d$ are centralized sub-Gamma random variables (but not necessarily independent) with variance factor $\nu^2>0$ and scale parameter $\kappa>0$ (i.e., $z_j\sim\sG(\nu^2,\kappa)$), then, for each $1\le r\le1+\log(d)$ and $d\ge2$,
\be
\E^{1/r}\|\z\|_\infty^r\le\kappa\log(2d)+(\nu^2+1)\log^{1/2}(2d),\label{eq:ubd:subGam}
\ee
where $\z=(z_1,\ldots,z_d)\tt$.
\end{lemma}
The proof of the lemma is provided in Appendix~\ref{app:proof:Emax}. It is also worthwhile noting that under Assumption \ref{assump:ma:loss:prime}(iii), $z_{ij}=x_{ij}^2-\E(x_{ij}^2)$ are centralized $\sG(128\sigma_X^4,8\sqrt2\sigma_X^2)$ random variables \citep[Sections 4--5]{Zhang:Chen:2021}. Then, Lemma \ref{lem:Emax} immediately yields that
\bse
\E\left(\max_{1\le j\le d}|z_{ij}|^r\right)\le\left\{8\sqrt2\sigma_X^2\log(2d)+(1+128\sigma_X^4)\log^{1/2}(2d)\right\}^r
\ese
for $1\le r\le1+\log(d)$. In the light of this, we have, for $1\le r\le1+\log(d)$ and $d\ge2$,
\be
\E^{\frac1{2r}}\|\X_i\|_\infty^{2r}&=&\left[\E^{\frac1r}\left\{\max_{1\le j\le d}|x_{ij}^2-\E(x_{ij}^2)+\E(x_{ij}^2)|^m\right\}\right]^{\frac12}\n\\
&\le&\left[\E^{\frac1r}\left\{\max_{1\le j\le d}|x_{ij}^2-\E(x_{ij}^2)|^r\right\}+\max_{1\le j\le d}\E(x_{ij}^2)\right]^{\frac12}\n\\
&\le&\left[8\sqrt2\sigma_X^2\log(2d)+(1+128\sigma_X^4)\log^{1/2}(2d)+\max_{1\le j\le d}\E(x_{ij}^2)\right]^{1/2}\n\\
&\le&\log^{1/2}(2d)\left\{8\sqrt2\sigma_X^2+1+128\sigma_X^4+4\sigma_X^2\right\}^{1/2},\label{eq:ubd:Xr}
\ee
where the first inequality follows from the triangle inequality of the $L_\infty$-norm and Minkowski's inequality and last inequality comes from $\E(x_{ij}^2)\le4\sigma_X^2$ and $\log(2d)>1$. The inequality in the form of \eqref{eq:ubd:subGam} or \eqref{eq:ubd:Xr} plays an important role in the literature concerning model selection and model averaging (e.g., \citealp{Chetverikov:etal:2021,Chen:etal:2023}). Such bounds also provide an immediate instrument for bounding the $L_\infty$-norm of sub-Gaussian/Gamma random vectors and may also have independent theoretical interest. A similar result has also been established in Section 7 of \cite{Zhang:Chen:2021} under Bernstein's moment condition. Moreover, in Assumptions 1 and 2 of \cite{Chetverikov:etal:2021}, they directly imposed some growth condition on $\E^{1/r}\|\X_i\|_\infty^r$.

Let \begin{equation*}
p_n=\min\left(1,\pi_{R,n}+2\sum_{m=1}^M \exp\left[\log(d_m)\left\{1-\frac{nh_{m,n}^2}{20c_\psi\log(d_m)} \right\}\right]\right).
\end{equation*}
The quantity $p_n$ bounds the failure probability of the candidate-estimation event. Now we provide the following result regarding the excess risk of $\wh\w$.

\begin{theorem}[Excess risk bound]\label{thm:risk:ubd}
Under Assumptions \ref{assump:Q}, \ref{assump:ma:score}, \ref{assump:ma:re}, \ref{assump:ma:loss:prime} and \ref{assump:ma:upper}, suppose $0<h_{m,n}\le1$ and $s_mh_{m,n}/\{c_R(1-\rho)\}<r_n$ for $1\le m\le M$. 
Suppose also that there exists a deterministic sequence $c_{\beta,n}>0$ such that
$\max_{1\le m\le M}\E^{1/4}\|\wh\bb_m-\bb_m^\ast\|_1^4\le c_{\beta,n}$. Then, for every $d\ge2$, $t>0$ and $n\ge\max\{2,\lceil2C_1^2M\log(C_1^2M)\rceil\}$,
\begin{equation*}
P\left(0\le\frac{R_n(\wh\w)}n-\inf_{\w\in\calW}\frac{R_n(\w)}n
\le2\bar\varepsilon_n\right)\ge1-\bar\delta_n,
\end{equation*}
where $C_1^2=\max(15c_D,9c_H)$, $\bar\varepsilon_n=\bar\varepsilon_{n,\cand}+\bar\varepsilon_{n,\weigh}$, with
\bse
\bar\varepsilon_{n,\cand}
&=&(\bar\sigma_H+4L\sigma_X\bar\sigma v_M^\ast)\log^{1/2}(2d)\notag\\
&&\times \max_{1\le m\le M}\left[\frac{s_m^2h_{m,n}^2}{c_R^2(1-\rho)^2}+c_{\beta,n}^2\min\left\{1,\pi_{R,n}+2d_m\exp\left(-\frac{nh_{m,n}^2}{20c_\psi}\right)\right\}^{1/2}\right]^{1/2}\notag\\
&&+\frac{L\bar\sigma^2\log(2d)\{\max_{1\le m\le M}(s_mh_{m,n})\}^2}{c_R^2(1-\rho)^2}+CL\log(2d)c_{\beta,n}^2p_n^{1/4}\notag\\
&& +\frac{t\log^{1/2}(nd)\max_{1\le m\le M}(s_mh_{m,n})}{c_R(1-\rho)}
\left\{c_H+C_1\sqrt{\frac{M\log (n)}{n}}+2L(v_M^\ast+r_n)t\log^{1/2}(nd)\right\},
\ese
\bse
\bar\varepsilon_{n,\weigh}
&=&C_1\sqrt{\frac{M\log (n)}{n}}+\frac{v_M^\ast}{\sqrt n}\{\bar\sigma_H\log^{1/2}(2d)+2Lv_M^\ast\bar\sigma^2\log(2d)\}\\
&&+\frac{v_M^\ast t\log^{1/2}(nd)}{\sqrt n}
\left\{c_H+C_1\sqrt{\frac{M\log (n)}{n}}+2Lv_M^\ast t\log^{1/2}(nd)\right\}
+\frac{c_{\mathrm{SR}}^\ast|\phi_n|s_M^\ast}{n}
\ese
and
\be
\bar\delta_n
&=&\pi_{R,n}+\pi_{S,n}+2\sum_{m=1}^M \exp\left[\log(d_m)\left\{1 -\frac{nh_{m,n}^2}{20c_\psi\log(d_m)}\right\}\right]
+2\exp\left\{\log(nd)\left(1-\frac{t^2}{2\sigma_X^2}\right)\right\}\notag\\
&&+2n^{-3M/2}+2n^{-M/2}.\label{eq:risk:errors}
\ee
with $\bar\sigma_H=\{8(4!c_H^3+c_H^4)\}^{1/4}\bar\sigma$ and $\bar\sigma=\{128\sigma_X^4+8\sqrt2\sigma_X^2+1+4\sigma_X^2\}^{1/2}$. The constant $C>0$ depends only on the fixed constants in the assumptions.
\end{theorem}
The proof is provided in Appendix~\ref{app:proof:risk}. Theorem \ref{thm:risk:ubd} provides theoretical guarantee for our proposed model averaging method in terms of the excess risk. The terms $\bar\varepsilon_{n,\cand}$ and $\bar\varepsilon_{n,\weigh}$ in \eqref{eq:risk:errors} correspond to the errors by candidate estimation and weighting scheme, respectively. The excess risk converges to zero in probability if $\bar\varepsilon_{n,\cand}+\bar\varepsilon_{n,\weigh}\to0$ and $\bar\delta_n\to0$, where the sequence $c_{\beta,n}$ in $\bar\varepsilon_{n,\cand}$ is allowed to increase with $n$. Under the configuration of $h_{m,n}$ in Remark \ref{rek:rloss},  $\bar\delta_n\le\pi_{R,n}+\pi_{S,n}+2\sum_{m=1}^M d_m^{-29/20}
+2(nd)^{1-t^2/(2\sigma_X^2)}
+2n^{-3M/2}+2n^{-M/2}$.


We have established the non-asymptotic bounds for the proposed model averaging method in terms of relative loss and risk. This allows us to assess the scaling law of our proposed model averaging under $l_1$-norm. To this end, we further assume that $\{\calX_i,Y_i\}_{i=1}^n$ are random variables on the probability space $(\Omega,\calA,P)$, where the \textit{true but unknown} law of  the data generating process $P$ belongs to a family of probability measures $\calP$ defined on the fixed measurable space $(\Omega,\calA)$. In principle, $\bar\varepsilon_n$ and $\bar\delta_n$ in Theorem \ref{thm:risk:ubd} depend on $P$. Rigorously, they should be considered as functionals on $\calP$ and thus we write $\bar\varepsilon_n=\bar\varepsilon_n(P)$ and $\bar\delta_n=\bar\delta_n(P)$. In the remainder of the study, we denote $\sup_{P\in\calP}\bar\delta_n(P)=\bar\delta_n^\ast$. We fix the fitting and weight-selection criteria and set of tuning parameters under every $P\in\calP$. For each $P$, write $R_{n,P}(\w)$ for $R_n(\w)$ under $P$. We aim to assess the difference between $\wh\theta_n=R_{n,P}(\wh\w)/n$ and $\theta(P)=\inf_{\w\in\calW}R_{n,P}(\w)/n$. To this end, for each $P_0,P_1\in\calP$, denote
\bse
\Delta_n(P_0,P_1)=\inf_{\w\in\calW}\left\{\frac{R_{n,P_0}(\w)}{n}+\frac{R_{n,P_1}(\w)}{n}\right\}-\{\theta(P_0)+\theta(P_1)\},
\ese
which represents the best possible relative risk that the sum of two risks can achieve, relative to $\theta(P_0)+\theta(P_1)$. It is worthwhile noting that $\Delta_n(P_0,P_1)$ typically is no small than $0$ and ``$=$'' is achieved when $R_{n,P_0}(\w)/n$ and $R_{n,P_1}(\w)/n$ share the same point of minimum. Thus if $\Delta_n(P_0,P_1)>0$, $\inf_{\w\in\calW}R_{n,P }(\w)/n$ is identifiable at $P_0$ and $P_1$. We need the following additional assumption.

\begin{assumption}\label{assump:P}
(i) There exists a positive constant $c_\theta$ such that $\sup_{P\in\calP}\E_P^{1/2}|\wh\theta_n-\theta(P)|^2\le c_\theta$.
(ii) There exist two probability measures $P_0$ and $P_1$ in $\calP$ and some $0<\alpha_0<1/2$ such that $\sup_{A\in \sigma\{(\calX_i,Y_i):1\le i\le n\}}
|P_0(A)-P_1(A)|
\le1-\alpha_0$ and $\Delta_n(P_0,P_1)\ge c_P\bar\varepsilon_n^\ast$.
(iii) $\sup_{P\in\calP}\bar\varepsilon_n(P)=C_P\bar\varepsilon_n^\ast$ and $\inf_{P\in\calP}\bar\varepsilon_n(P)=c_P\bar\varepsilon_n^\ast$ for some $C_P>c_P/2>0$ that are irrelevant to $P$ and $n$.
\end{assumption}

Part (i) of Assumption \ref{assump:P} imposes a basic moment condition over $\calP$. Whereas, the first part of (ii) of Assumption \ref{assump:P} excludes the most extreme case where $\sup_{A\in \calA}|P_0(A)-P_1(A)|=1$ (i.e., there exists an event $A$ such that $P_0(A)=0=1-P_1(A)$ or $P_1(A)=0=1-P_0(A)$ for the selected pair $P_0,P_1$).
This condition can be further reduced to a more straightforward condition if $(Y_i,\eta_{0i})$'s are independent and identically distributed random variables whose probability distribution density function is given by $f(y_i,\eta_{0i})=p_0(y_i\mid\eta_i\mid \eta_{0i})\pi(\eta_{0i})=\exp\{y_i\eta_{0i}-b(\eta_{0i})\}\pi(\eta_{0i})$, where $b(\cdot)$ is a known smooth function and $\pi(\cdot)$ is the prior of $\eta_{0i}$. Under this setup, we can denote the Radon-Nikodym derivative of $P_0$ (or $P_1$) by $\prod_{i=1}^nf(y_i,\eta_{0i})$ (or $\prod_{i=1}^nf(y_i,\eta_{0i}^\prime)$), relative to a common dominating measure. Under this setup, the conditional sample densities under $P_0$ and $P_1$ are $\prod_{i=1}^nf(y_i,\eta_{0i})$ and $\prod_{i=1}^nf(y_i,\eta'_{0i})$, respectively. Then, by Scheff\'e's Theorem (Lemma 2.1 of \citealp{Tsybakov:2009}) and Lemma 2.6 of \cite{Tsybakov:2009}, we obtain that
\begin{equation*}
\sup_{A\in\sigma\{(\calX_i,Y_i):1\le i\le n\}}|P_0(A)-P_1(A)|
\le1-\frac12\exp\left[-n\E_{P_0}\left\{\frac{b^{(2)}(\bar\eta)(\eta_{01}-\eta'_{01})^2}{2}\right\}\right],
\end{equation*}
where $\E_{P_0}(\cdot)$ means that the expectation is taken with respect to $P_0$, $b^{(2)}(t)=d^2b(t)/dt^2$ and $\bar\eta$ lies between $\eta_{01}$ and $\eta'_{01}$.
If we further assume that $b^{(2)}(t)$ is bounded above by a positive constant $c_v$ on the relevant parameter intervals, the first part of (ii) of Assumption \ref{assump:P} is evidently satisfied if we set $\eta^\prime_{0i}=\eta_{0i}+\{-2\log(2\alpha_0)/(c_vn)\}^{1/2}$ almost surely 
for all $1\le i\le n$, provided that the perturbed parameters remain in the natural parameter space. 
The second part of (ii) in Assumption \ref{assump:P} poses requirement on the identifiability of $\inf_{\w\in\calW}R_{n,P }(\w)/n$ at $P_0$ and $P_1$.  
Part (iii) of Assumption \ref{assump:P} basically means that the family of data generating processes $\calP$ does not dramatically affect the behavior of $\bar\varepsilon_n(P)$ and we will provide some further discussions regarding this issue in Remark \ref{remk:rate} below.

\begin{theorem}[Scaling law of model averaging methods]\label{thm:risk:minimax}
If Theorem \ref{thm:risk:ubd} is guaranteed for every $P\in\calP$, under Assumption \ref{assump:P},
\begin{equation*}
\frac{\alpha_0c_P}{2}\bar\varepsilon_n^\ast
\le\sup_{P\in\calP}\E_P|\wh\theta_n-\theta(P)|
\le c_\theta(\bar\delta_n^\ast)^{1/2}+2C_P\bar\varepsilon_n^\ast,
\end{equation*}
where $\E_P(\cdot)$ means that the expectation is taken with respect to $P$.
\end{theorem}

The proof of Theorem \ref{thm:risk:minimax} is deferred to Appendix~\ref{app:proof:theorem4}. Theorem \ref{thm:risk:minimax} provides the scaling law for the proposed model averaging method. This theoretical result provides certain guide to the configuration of orders of $M$, $d$ and $n$ in practical situation.

\begin{remark}\label{remk:rate}
If $(\bar\delta_n^\ast)^{1/2}=O(\bar\varepsilon_n^\ast)$, Theorem \ref{thm:risk:minimax} indicates that $\sup_{P\in\calP}\E_P|\wh\theta_n-\theta(P)|\asymp\bar\varepsilon_n^\ast$. In particular, if we set $h_{\min}=7\sqrt{c_\psi}\log^{1/2}(d_{\ast M})/n^{1/2}$ and $h_M^\ast=c_T\log^{1/2+\alpha}(d)/n^{1/2}$ for some positive constant $c_T$ and $\alpha>0$, with $d_{\ast M}\ge2$. The constants used in these tuning choices are uniformly bounded over $\calP$. Under the finite-sample restriction in Theorem \ref{thm:risk:ubd}, the tail bound in \eqref{eq:risk:errors} satisfies
\begin{equation*}
\bar\delta_n(P)\le\pi_{R,n}(P)+\pi_{S,n}(P)+2d_{\ast M}^{-49/20}\sum_{m=1}^M d_m
+2(nd)^{1-t^2/(2\sigma_X^2)}+2n^{-3M/2}+2n^{-M/2}.
\end{equation*}
In addition, by \eqref{eq:risk:errors}, we can write
\begin{align*}
\bar\varepsilon_n(P)
&=K_1(P)\frac{\log^{1+\alpha}(d)+L\{v_M^\ast(P)+r_n\}\log^{3/2+\alpha}(d)}{n^{1/2}}\\
&\quad+K_2(P)\left[\sqrt{\frac{M\log (n)}{n}}+
\frac{v_M^\ast(P)}{n^{1/2}}\{\log^{1/2}(d)+Lv_M^\ast(P)\log(d)\}\right],
\end{align*}
where
\begin{equation*}
K_1(P)=\frac{n^{1/2}\bar\varepsilon_{n,\mathrm{cand}}(P)}
{\log^{1+\alpha}(d)+L\{v_M^\ast(P)+r_n\}\log^{3/2+\alpha}(d)},
\end{equation*}
and
\begin{equation*}
K_2(P)=\frac{n^{1/2}\bar\varepsilon_{n,\mathrm{weight}}(P)}
{\sqrt{M\log (n)}+v_M^\ast(P)\{\log^{1/2}(d)+Lv_M^\ast(P)\log(d)\}}.
\end{equation*}
Assume that $K_i(P)$'s are bounded from above and below by positive constants, uniformly for all $P\in\calP$ and $n$, for $i=1,2$. In addition, when we set $t^2=4\sigma_X^2$, the design-tail term is bounded by $2/(nd)$. Suppose that $(\bar\delta_n^\ast)^{1/2}=o(\bar\varepsilon_n^\ast)$. In the following display, $v_M^\ast=\sup_{P\in\calP}v_M^\ast(P)$. Combining this with Theorem \ref{thm:risk:minimax} and Assumption \ref{assump:P}(iii), it is readily seen that
\begin{align*}
\sup_{P\in\calP}\E_P|\wh\theta_n-\theta(P)|
&\asymp\frac{\log^{1+\alpha}(d)+L(v_M^\ast+r_n)\log^{3/2+\alpha}(d)}{n^{1/2}}+\sqrt{\frac{M\log(n) }{n}}\\
&\quad+\frac{v_M^\ast}{n^{1/2}}\{\log^{1/2}(d)+Lv_M^\ast\log(d)\}.
\end{align*}
In addition, if we further assume that $d/n=\gamma\in(1,\infty)$ and $M^{1/2}\asymp\log^\alpha(n)$, the scaling law becomes $$\frac{\gamma^{1/2}}{d^{1/2}}\{\log^{1+\alpha}(d)+L(v_M^\ast+r_n)\log^{3/2+\alpha}(d)\}+\frac{\gamma^{1/2}v_M^\ast}{d^{1/2}}\{\log^{1/2}(d)+Lv_M^\ast\log(d)\}.$$
If $v_M^\ast=O(1)$, the rate reduces to $\gamma^{1/2}\{\log^{1+\alpha}(d)+L\log^{3/2+\alpha}(d)\}/d^{1/2}$, whose rate function decreases for all sufficiently large $d$.
\end{remark}

\section{Simulation Studies}\label{sec:simu}
In this section, we adopt high-dimensional probit regression to assess the effectiveness of our proposed method and verify the theoretical results. Further simulation studies under logistic and Poisson regression simulations are reported in Appendices~\ref{app:logistic-simulation} and~\ref{app:poisson-simulation}, respectively.

\subsection{Comparison with different competing methods}\label{subsec:probit-simulation}

We consider two model averaging methods based on different choices of the predetermined parameter $\phi_n$ in \eqref{eq:Cw}. In specific, inspired by the Akaike information criterion and Bayes information criterion, we consider the case where $\phi_n = 2$ and $\log(n)$ and we denote them as $\MA_2$ and $\MA_{\log(n)}$, respectively.
We employ several model averaging and model selection methods as competing method.  Additionally, we also include two benchmark model averaging methods for comparison, namely, $\MA_\eqw$ that assigns equal weights to all candidate models and $\MA_\orc$ which is based on the weights obtained by directly minimizing the loss $L_n(\w)$ over all $\w \in \mathcal{W}$. Note that the $\MA_\orc$ is not accessible in practice as it relies on the unknown true values $\{\eta_{0i}\}_{i=1}^n$. To ensure a fair comparison with our proposed model averaging methods $\MA_2$ and $\MA_{\log(n)}$, we also consider their model selection counterparts and we denote them by $\MS_2$ and $\MS_{\log(n)}$, respectively. To facilitate the comparison, we provide three benchmarks: the minimal loss ($L_{\min}$), the average loss ($\overline{L}_M$) and the model similarity measure ($\zeta$).  Specifically, $L_{\min}$ is the smallest losses among all the candidate models, serving as a benchmark for the best  performance of an individual model. Moreover, the average model loss $\overline{L}_M$ is the average loss of candidate models over all the replications, which quantifies the overall performance level of all the candidate models. Besides, following \cite{Chen:Yu:Zhang:2024} and \cite{Yu:Zhang:Liang:2025}, we consider the following similarity measure,
$\zeta=  {2 \sum_{1 \leq m < m_1 \leq M} \widehat{c}_{m,m_1}}/{\{M(M-1) ( \sum_{m=1}^{M} \widehat{\sigma}_m / M )^2\}}$,
where $\widehat{c}_{m,m_1}$ is the sample covariance between the losses of the $m$-th and $m_1$-th candidate models across all the replications, and $\widehat{\sigma}_m$ is the sample standard deviation of the losses of the $m$th model. A higher value of $\zeta$ indicates greater similarity among candidate models.

The data are generated independently by a Bernoulli distribution with $P(Y_i=1)=1-P(Y_i=0)=p_{0i}$, where $p_{0i}=\Phi(\eta_{0i})$ and linear predictor $\eta_{0i}=\calX_i\tt\bb_0$, with $\Phi(\cdot)$ being the probability distribution function of the standard normal distribution. The $d$-dimensional covariates are independently generated from $\mathrm{Normal}(0,1)$. To mimic the possible model misspecification, the first covariate is deliberately omitted from all the candidate models. We consider the following two coefficient configurations for the sparsity of $\bb_0$:
\begin{itemize}
  \item \textbf{$L_0$-type sparsity:} The true coefficient vector is
  $\bb_0\tt=(2,\beta_2,\ldots,\beta_{\mathrm{spa}},0,\ldots,0)$, where
  $\mathrm{spa}$ denotes the number of nonzero coefficients. For  $j=2,\ldots,\mathrm{spa}$, independently draw $Z_j\sim\mathrm{Normal}(0,1)$ and $S_j$ uniformly from $\{-1,1\}$, and set  $\beta_j=0.4S_j|1+0.3Z_j|$.  This configuration introduces an $L_0$-type sparsity to $\bb_0$.
  \item \textbf{$L_2$-type sparsity:} We  first form the direction
  $\mathbf a=(a_2,\ldots,a_d)\tt$, where $a_2,\ldots,a_5$ are independently drawn  from $\mathrm{Normal}(2.5,1.8)$ and independently multiplied by either  $+1$ or $-1$ with equal probability, while  $a_6,\ldots,a_d$ are independently generated from  $\mathrm{Uniform}(-0.05,0.05)$. The true coefficient vector is  $\bb_0\tt=(0.15r,r\sqrt{1-0.15^2}\,\mathbf a\tt/\|\mathbf a\|_2)$, so that
  $\|\bb_0\|_2=r$,   which poses an $L_2$-type sparsity.
\end{itemize}
Under the $L_0$-type design, we use $\mathrm{spa}\in\{5,10\}$. Whereas for the $L_2$-type design, we use $\|\bb_0\|_2\in\{1.5,3\}$. In both designs, $d\in\{100,150,200\}$ for $n=50$, $d\in\{200,300,400\}$ for $n=100$, and $d\in\{400,600,800\}$ for $n=200$.   We adopt
\texttt{glmnet} \citep{Friedman:etal:2010} with \texttt{family = binomial(link = "probit")} and \texttt{alpha = 1} to fit the data. All the covariates are standardized and centralized and an unpenalized intercept is always included in the regression. 
We partition the set of  covariates into three subsets. For each subset, we use the default \texttt{glmnet} procedure to construct a path of $20$ tuning parameters, which are equally spaced on the logarithmic scale from the data-dependent maximum \(\lambda_{\max}\) to \(r\lambda_{\max}\). We set \(r=10^{-3}\) for the \(L_0\)-type design and \(r=10^{-2}\) for the \(L_2\)-type design, respectively.  This leads to $M=60$ candidate models. In each setting, $1000$ replications are generated. In Tables \ref{table:probit_L0_s5s10}--\ref{table:probit_L2_norms} we report the average relative losses (scaled by the loss of $\MA_\orc$) by our proposed methods
$\MA_2$, $\MA_{\log(n)}$, the competing methods $\MA_\eqw$, $\MS_2$, $\MS_{\log(n)}$ and benchmarks $L_{\min}$ and $\overline L_M$. The averages of the similarity measure $\zeta$ are also reported.

\clearpage

\begin{table}[!t]
\centering
\resizebox{0.95\linewidth}{!}{%
\begin{tabular}{lccccccccc}
\toprule
$n$ & $d$ & $\mathrm{MA}_2$ & $\mathrm{MA}_{\log(n)}$ & $\mathrm{MA}_{\mathrm{eq}}$ & $\mathrm{MS}_2$ & $\mathrm{MS}_{\log(n)}$ & $L_{\min}$ & $\overline{L}_M$ & $\zeta$ \\
\midrule
\multicolumn{10}{c}{$\mathrm{spa}=5$} \\
\midrule
\multirow{3}{*}{50} & 100 & 3.0718 & 1.8092 & 6.3405 & 30.5373 & 2.0369 & 1.2862 & 18.1891 & 0.2500 \\
 & 150 & 1.8848 & 1.3059 & 3.3881 & 7.7722 & 2.1749 & 1.2468 & 6.2702 & 0.4141 \\
 & 200 & 1.6295 & 1.2266 & 2.9389 & 3.8324 & 2.1882 & 1.2159 & 4.8895 & 0.5350 \\
\hline
\multirow{3}{*}{100} & 200 & 2.7799 & 1.4654 & 5.4052 & 28.3868 & 1.9588 & 1.2795 & 14.6760 & 0.2599 \\
 & 300 & 1.6741 & 1.1461 & 3.0737 & 7.7209 & 2.0757 & 1.2532 & 5.7816 & 0.4176 \\
 & 400 & 1.4591 & 1.1633 & 2.6770 & 3.6938 & 2.1771 & 1.2270 & 4.5940 & 0.5116 \\
\hline
\multirow{3}{*}{200} & 400 & 2.5950 & 1.2726 & 4.7089 & 27.3952 & 1.9140 & 1.2745 & 12.5007 & 0.2839 \\
 & 600 & 1.5738 & 1.1136 & 2.8267 & 7.7621 & 2.0374 & 1.2527 & 5.4550 & 0.4156 \\
 & 800 & 1.3693 & 1.1996 & 2.5038 & 3.5012 & 2.1201 & 1.2316 & 4.3996 & 0.4860 \\
\midrule
\multicolumn{10}{c}{$\mathrm{spa}=10$} \\
\midrule
\multirow{3}{*}{50} & 100 & 2.8443 & 1.7199 & 5.8198 & 25.6926 & 2.1703 & 1.2968 & 16.6556 & 0.2287 \\
 & 150 & 1.7869 & 1.2825 & 3.1954 & 7.2561 & 2.2856 & 1.2473 & 5.9350 & 0.4075 \\
 & 200 & 1.5651 & 1.2316 & 2.8010 & 3.6729 & 2.3216 & 1.2129 & 4.7105 & 0.5149 \\
\hline
\multirow{3}{*}{100} & 200 & 2.5646 & 1.4078 & 4.9687 & 23.9603 & 2.0800 & 1.2764 & 13.3468 & 0.2382 \\
 & 300 & 1.6107 & 1.1589 & 2.9045 & 7.0653 & 2.1907 & 1.2442 & 5.5033 & 0.4182 \\
 & 400 & 1.4047 & 1.1778 & 2.5557 & 3.3873 & 2.2656 & 1.2164 & 4.4122 & 0.4994 \\
\hline
\multirow{3}{*}{200} & 400 & 2.4363 & 1.2524 & 4.4411 & 23.5318 & 2.0296 & 1.2616 & 11.8374 & 0.2955 \\
 & 600 & 1.5110 & 1.1360 & 2.6812 & 7.0464 & 2.1523 & 1.2420 & 5.2027 & 0.4120 \\
 & 800 & 1.3286 & 1.2291 & 2.3808 & 3.1985 & 2.2240 & 1.2205 & 4.2223 & 0.4761 \\
\bottomrule
\end{tabular}%
}
\caption{Relative loss (scaled by the loss of $\MA_\orc$) with $L_0$-type sparsity for probit regression under different sparsity levels $\mathrm{spa}$.}
\label{table:probit_L0_s5s10}
\end{table}

\begin{table}[!t]
\centering
\resizebox{0.95\linewidth}{!}{%
\begin{tabular}{lccccccccc}
\toprule
$n$ & $d$ & $\mathrm{MA}_2$ & $\mathrm{MA}_{\log(n)}$ & $\mathrm{MA}_{\mathrm{eq}}$ & $\mathrm{MS}_2$ & $\mathrm{MS}_{\log(n)}$ & $L_{\min}$ & $\overline{L}_M$ & $\zeta$ \\
\midrule
\multicolumn{10}{c}{$\|\bb_0\|_2=1.5$} \\
\midrule
\multirow{3}{*}{50} & 100 & 3.7911 & 2.1456 & 3.8965 & 13.5989 & 1.9625 & 1.0703 & 10.4209 & 0.3061 \\
 & 150 & 2.5956 & 1.6049 & 3.1722 & 5.9753 & 1.9826 & 1.0634 & 6.3845 & 0.4338 \\
 & 200 & 2.2051 & 1.4606 & 2.8365 & 3.5423 & 1.9079 & 1.0584 & 5.1726 & 0.5324 \\
\hline
\multirow{3}{*}{100} & 200 & 4.2683 & 2.0784 & 4.3700 & 11.3449 & 1.8275 & 1.0457 & 12.2555 & 0.3148 \\
 & 300 & 2.8637 & 1.6045 & 3.6115 & 4.2375 & 1.8499 & 1.0390 & 7.7255 & 0.4258 \\
 & 400 & 2.3914 & 1.5556 & 3.3055 & 2.4690 & 1.8810 & 1.0362 & 6.4498 & 0.4843 \\
\hline
\multirow{3}{*}{200} & 400 & 4.6724 & 1.6747 & 5.1872 & 10.2096 & 1.7561 & 1.0566 & 15.0550 & 0.3245 \\
 & 600 & 2.9445 & 1.5006 & 4.3481 & 2.8498 & 1.7601 & 1.0492 & 9.7794 & 0.4169 \\
 & 800 & 2.4589 & 1.6004 & 4.0215 & 1.6574 & 1.7519 & 1.0452 & 8.2748 & 0.4730 \\
\midrule
\multicolumn{10}{c}{$\|\bb_0\|_2=3$} \\
\midrule
\multirow{3}{*}{50} & 100 & 1.8652 & 1.6664 & 2.3929 & 3.0777 & 2.1218 & 1.0821 & 6.6658 & 0.3540 \\
 & 150 & 1.4921 & 1.6016 & 1.9211 & 2.0582 & 2.2657 & 1.0678 & 4.2917 & 0.4360 \\
 & 200 & 1.3886 & 1.6378 & 1.7479 & 1.7238 & 2.3711 & 1.0611 & 3.5882 & 0.5240 \\
\hline
\multirow{3}{*}{100} & 200 & 1.8085 & 1.6636 & 2.6347 & 2.3952 & 2.0831 & 1.0664 & 7.6119 & 0.3804 \\
 & 300 & 1.4140 & 1.7109 & 2.1602 & 1.6237 & 2.0991 & 1.0548 & 5.0476 & 0.4278 \\
 & 400 & 1.2961 & 1.8216 & 1.9825 & 1.4385 & 2.1379 & 1.0509 & 4.3155 & 0.4713 \\
\hline
\multirow{3}{*}{200} & 400 & 1.5938 & 1.7182 & 2.9642 & 1.7664 & 2.0251 & 1.0780 & 8.6845 & 0.3400 \\
 & 600 & 1.2369 & 1.9423 & 2.4562 & 1.3817 & 2.0490 & 1.0696 & 5.9599 & 0.4142 \\
 & 800 & 1.1685 & 2.0014 & 2.2580 & 1.3706 & 2.0469 & 1.0653 & 5.1151 & 0.4313 \\
\bottomrule
\end{tabular}%
}
\caption{Relative loss (scaled by the loss of $\MA_\orc$) with $L_2$-type sparsity for probit regression under $\|\bb_0\|_2=1.5$ and $\|\bb_0\|_2=3$.}
\label{table:probit_L2_norms}
\end{table}

From Tables \ref{table:probit_L0_s5s10} and  \ref{table:probit_L2_norms}, we have the following observations. First, the proposed $\MA$ outperforms its model selection counterparts in most of the cases. Second, in comparison to the $\MA_\eqw$, our proposed $\MA$ provides much better predictions in all the settings considered and such advantage becomes more pronounced when the between model similarity $\zeta$ is smaller and overall performance $\bar L_M$ is larger. Third, all the methods tend to have better performance when $n$ or $d$ becomes larger and this also echoes our findings in Corollary \ref{cor:ma:fit} and Theorem \ref{thm:loss:ubd}.
\subsection{ The behaviors of loss and scaling law under different $d$}
\begin{figure}[htbp]
  \centering
  \begin{subfigure}[t]{0.48\textwidth}
    \centering
    \includegraphics[width=\textwidth]{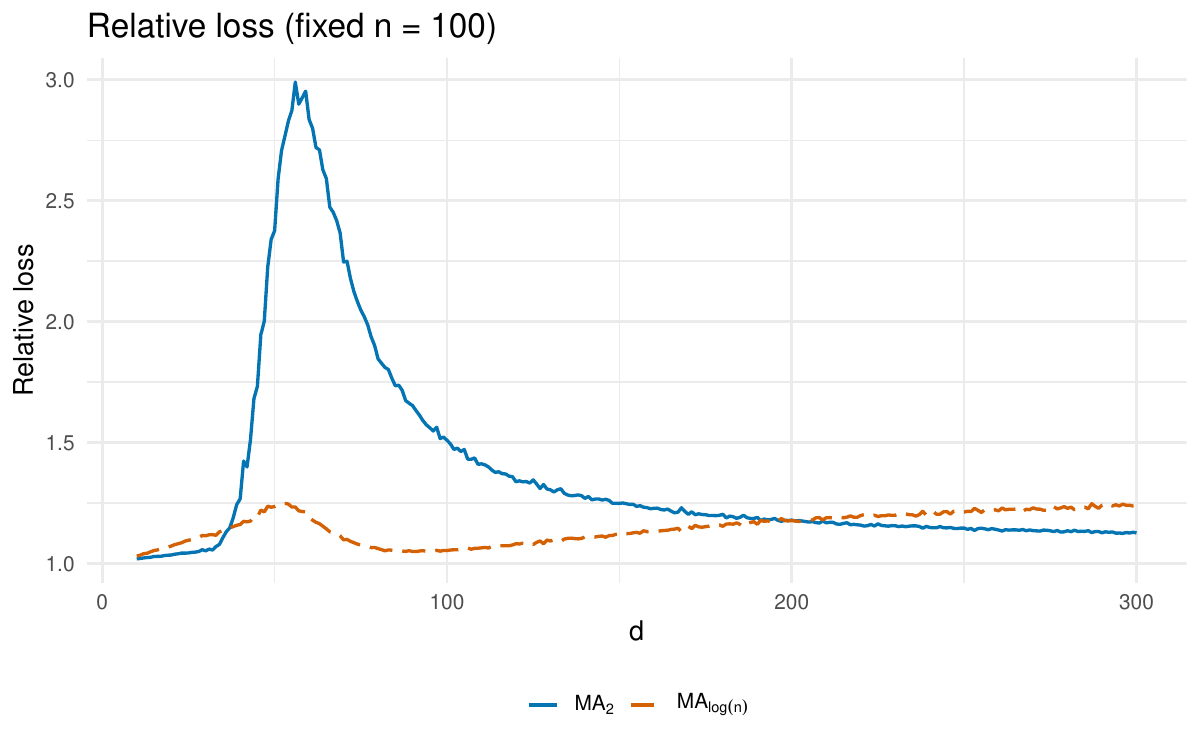}
    \caption{Relative loss.}
  \end{subfigure}
  \hfill
  \begin{subfigure}[t]{0.48\textwidth}
    \centering
    \includegraphics[width=\textwidth]{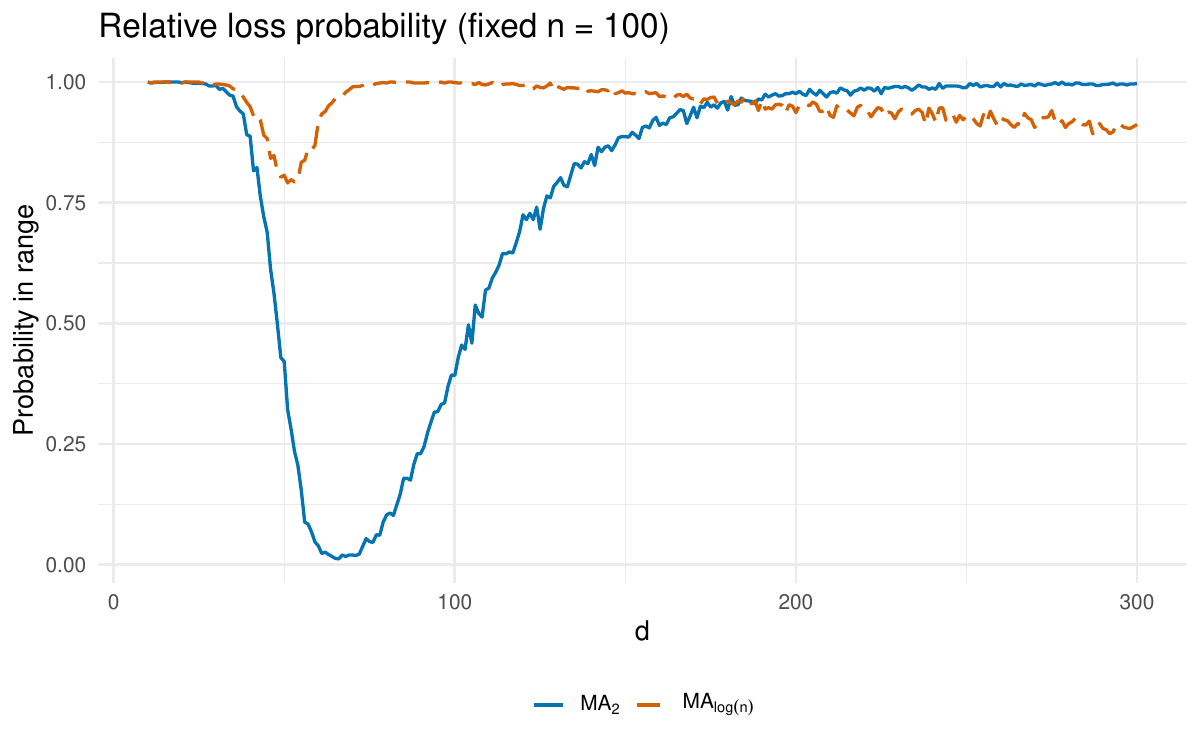}
    \caption{Probability within the theoretical range.}
  \end{subfigure}
  \caption{Relative loss and its corresponding probability for Probit regression with $\mathrm{spa}=5$ and $n=100$.}
  \label{fig:relative_loss_probit}
\end{figure}

Next, we assess the behaviors of our proposed $\MA$ method in terms of relative loss and scaling law as the dimension $d$ increases. We set
$n=100$, use the $L_0$-type design with $\mathrm{spa}=5$, and
$d\in\{10,\ldots,300\}$. The first covariate is deliberately omitted to mimic the situation where all the candidate models are misspecified. Ten candidate models are constructed on the complete
observable design using equally spaced tuning parameters between
$0.01\sqrt{\log(d-1)/n}$ and $0.50\sqrt{\log(d-1)/n}$.  We also  calculate the frequency that its relative loss lies into
$[1,1+2\Delta_{n,d}/(1-\Delta_{n,d})]$, where
$\Delta_{n,d}=0.5\sqrt{\log(d)}/n^{1/2-0.1}$. The results are reported in Figure~\ref{fig:relative_loss_probit}. We observe strong double decent phenomenon \citep{Belkin:etal:2019,Hastie:etal:2022} from Figure~\ref{fig:relative_loss_probit}
that the relative loss of $\MA_2$ first increases, reaches its maximum near
$d=60$ and then declines toward its optimal value one as $d$ increases. The coverage probability also demonstrate a similar ``double ascent'' phenomenon and reaches 0.997 at $d=300$. These observations echo the theoretical findings established in Theorem \ref{thm:loss:ubd}.

\begin{figure}[htbp]
  \centering
  \begin{subfigure}[t]{0.48\textwidth}
    \centering
    \includegraphics[width=\textwidth]{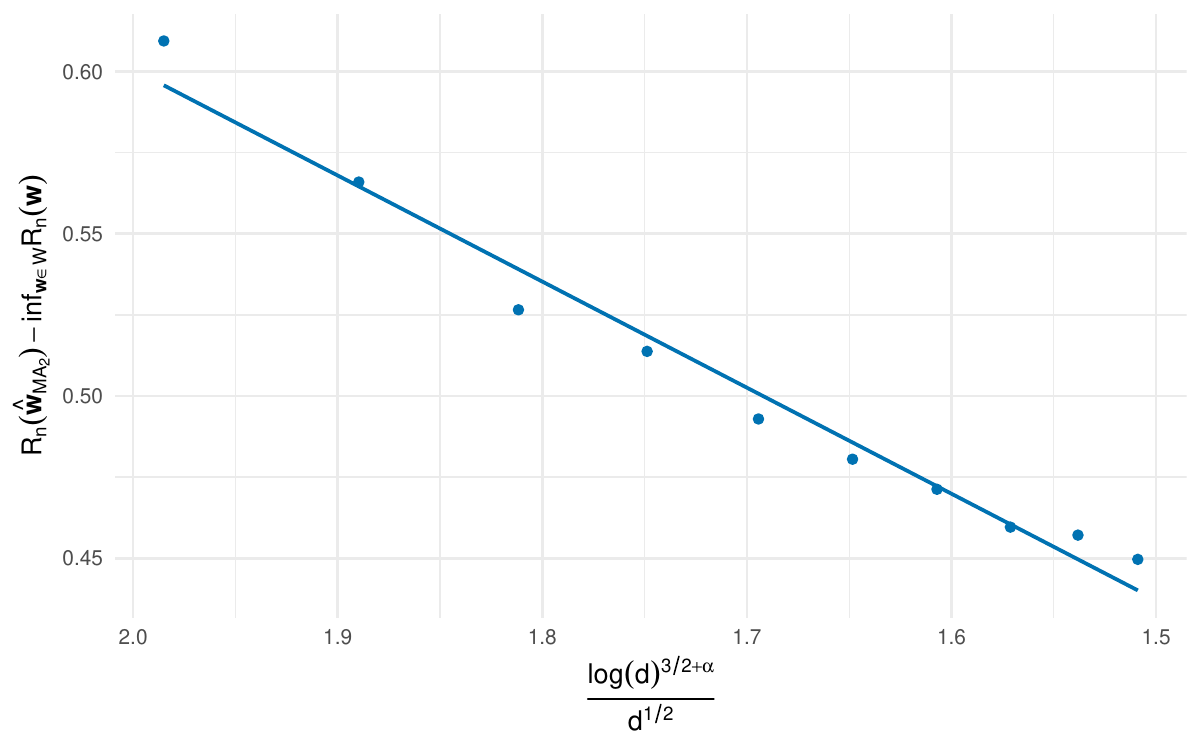}
    \caption{Misspecified models.}
  \end{subfigure}
  \hfill
  \begin{subfigure}[t]{0.48\textwidth}
    \centering
    \includegraphics[width=\textwidth]{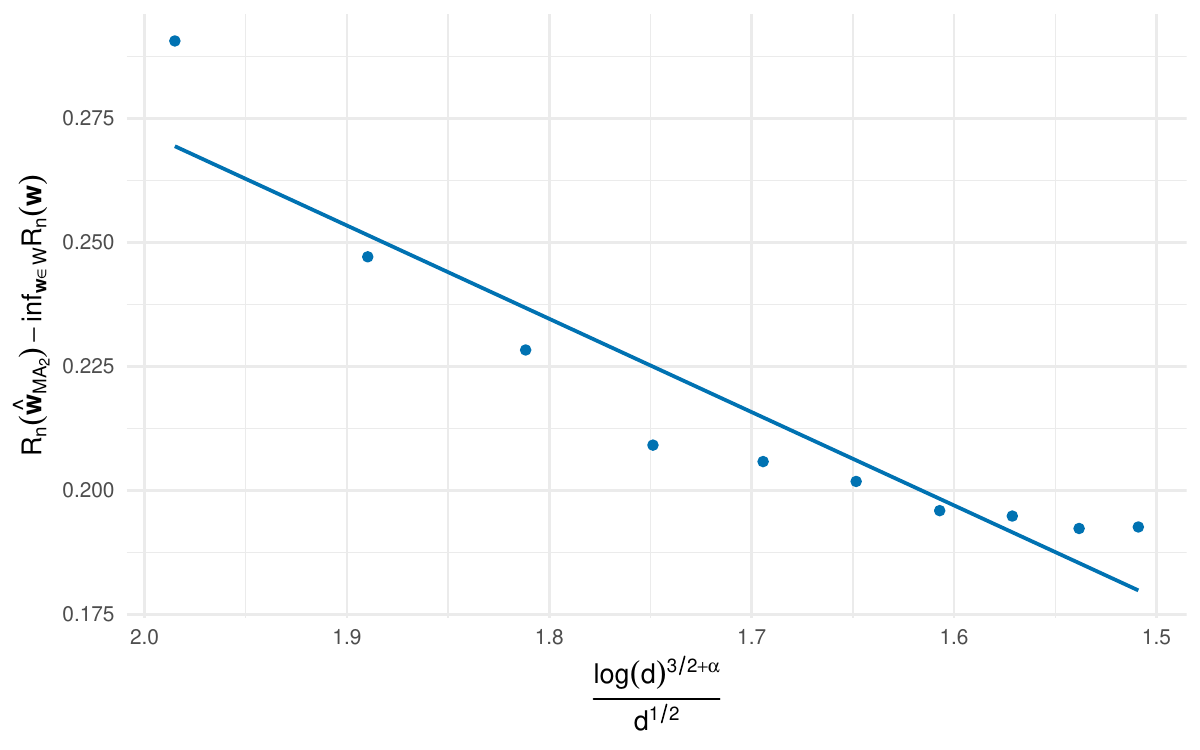}
    \caption{Correctly specified models.}
  \end{subfigure}
  \caption{Risk error of MA$_2$ relative to the oracle risk in probit regression.}
  \label{fig:risk_error_probit}
\end{figure}

To assess the theoretical results  in Theorem \ref{thm:risk:minimax} and Remark \ref{remk:rate}, we also examine the prediction risk of $\MA_2$ in the situation where ten candidate probit regressions with $\LASSO$ penalty are considered. To mimic the situation where all the candidate models are misspecified, the first covariate whose coefficient is $2$ is always omitted from all the candidate models. We also consider the situation where all the candidate models are correctly specified by setting this coefficient to zero. We set $d=2n$,  $n\in\{100,144,\ldots,500\}$  and $\alpha=0.5$. The tuning parameters are equally spaced between $0.03\sqrt{\log(d-1)/n}$ and $0.2\log^{1/2+\alpha}(d-1)/\sqrt n$. Each setting uses 500 training replications and 1,000 independent test replications per training sample.  The scatter plot of average empirical risks are provided in Figure~\ref{fig:risk_error_probit}, where the horizontal axis is $\log^{3/2+\alpha}(d)/d^{1/2}$ and the solid line is a reference curve fitted by ordinary least squares with an intercept. It is observed that the risk error  approximately decreases in linear rate as $\log^{3/2+\alpha}(d)/d^{1/2}$ decreases. This agrees with the theoretical rate discussed in Remark \ref{remk:rate} in general and this verifies our theoretical findings in Theorem \ref{thm:risk:minimax}. 

\section{Real-data Analysis}\label{sec:realdata}
We apply the proposed methods to  analyze  the Leukemia gene-expression data and the 2016 Survey of Consumer Finances (SCF) data. For each dataset, we compare $\MA_2$ and $\MA_{\log(n)}$ with equal-weight averaging and their model-selection counterparts, i.e., $\MS_2$ and $\MS_{\log(n)}$.   Our research interests are of twofold.  First, we fix the set of covariates and compare the predictive performances of our $\MA_2$ and $\MA_{\log(n)}$ over their  competing methods. Second, we assess how the empirical test loss changes with $d$. 


\subsection{Leukemia data}
The leukemia data were originally analyzed by \citet{Golub1999Science} and contain expression measurements for 3,571 genes from 72 patients. Of these patients, 47 have acute lymphoblastic leukemia (ALL) and 25 have acute myeloid leukemia (AML). We encode AML as $Y=1$ and ALL as $Y=0$, respectively. The data consist of the original 38-sample training cohort and 34-sample independent cohort. Each random split is performed separately within these two cohorts and preserves both response classes in the training and test samples. Thus, the cohort structure is retained while the training proportion varies.

We evaluate prediction using the average Kullback-Leibler divergence type loss in predicting the test data, whose index set is $\mathcal T$,
\begin{equation*}
\operatorname{LogLoss}=-\frac{1}{n_{\rm test}}\sum_{i\in\mathcal T}\left\{Y_i\log(\widehat p_i)+(1-Y_i)\log(1-\widehat p_i)\right\},
\end{equation*}
where $n_{\rm test}=\#(\mathcal T)$ and $\widehat p_i$ is the predicted probability for observation $i$. In both analyses, we fit ten candidate logistic models using $\LASSO$ with $\lambda_j=c_j\{\log(d-1)/n_{\rm train}\}^{1/2}$, where $d$ is the number of genes, $n_{\rm train}$ is the training-sample size and $c_j$ are equally spaced from 0.01 to 1.

\subsubsection{Comparing the prediction performance under different training sample size}
We first compare the methods using all 3,571 genes and set the training sample size as $n_{\rm train} = r_{\rm train} n $, with  $r_{\rm train} \in\{0.6,0.7\}$. We repeat the training--test splits for 1,000 times and summarize the test losses across splits.

\begin{table}[htbp]
\centering
\resizebox{\linewidth}{!}{
\begin{tabular}{lrrrrrrrrrr}
\toprule
 & \multicolumn{5}{c}{$r_{{\train}} = 0.7$ ($\zeta = 0.5827$)} & \multicolumn{5}{c}{$r_{\train} = 0.6$ ($\zeta = 0.4739$)} \\
\cmidrule(lr){2-6} \cmidrule(lr){7-11}
Statistic & $\MA_2$ & $\MA_{\log(n)}$ & $\MA_{\eqw}$ & $\MS_2$ & $\MS_{\log(n)}$ & $\MA_2$ & $\MA_{\log(n)}$ & $\MA_{\eqw}$ & $\MS_2$ & $\MS_{\log(n)}$ \\
\midrule
Mean & 0.1775 & 0.2443 & 0.2630 & 0.1948 & 0.2866 & 0.2021 & 0.2689 & 0.2898 & 0.2262 & 0.3221 \\
25\% & 0.1427 & 0.2148 & 0.2387 & 0.1529 & 0.2288 & 0.1698 & 0.2400 & 0.2674 & 0.1792 & 0.2541 \\
50\% & 0.1725 & 0.2394 & 0.2589 & 0.1947 & 0.2704 & 0.1951 & 0.2659 & 0.2864 & 0.2219 & 0.3144 \\
75\% & 0.2021 & 0.2677 & 0.2824 & 0.2335 & 0.3389 & 0.2267 & 0.2947 & 0.3084 & 0.2637 & 0.3879 \\
\bottomrule
\end{tabular}}
\caption{ Results for the comparison of losses by different methods in the analysis of leukemia data.} \label{tab:leukemia}
\end{table}

Table~\ref{tab:leukemia} reports the sample average, 25\%, 50\% and 75\% quantiles of losses under different level of $r_{\rm train}$.  It is observed that $\MA_2$ has the smallest average Kullback-Leibler divergence type loss in all the settings. In addition $\MA_{\log(n)}$ also outperforms its model selection counterpart $\MS_{\log(n)}$ and  equal-weight averaging in all the settings.

\subsubsection{Assessing the scaling law of prediction loss}
\begin{figure}[htbp]
\centering
  \includegraphics[width=\textwidth]{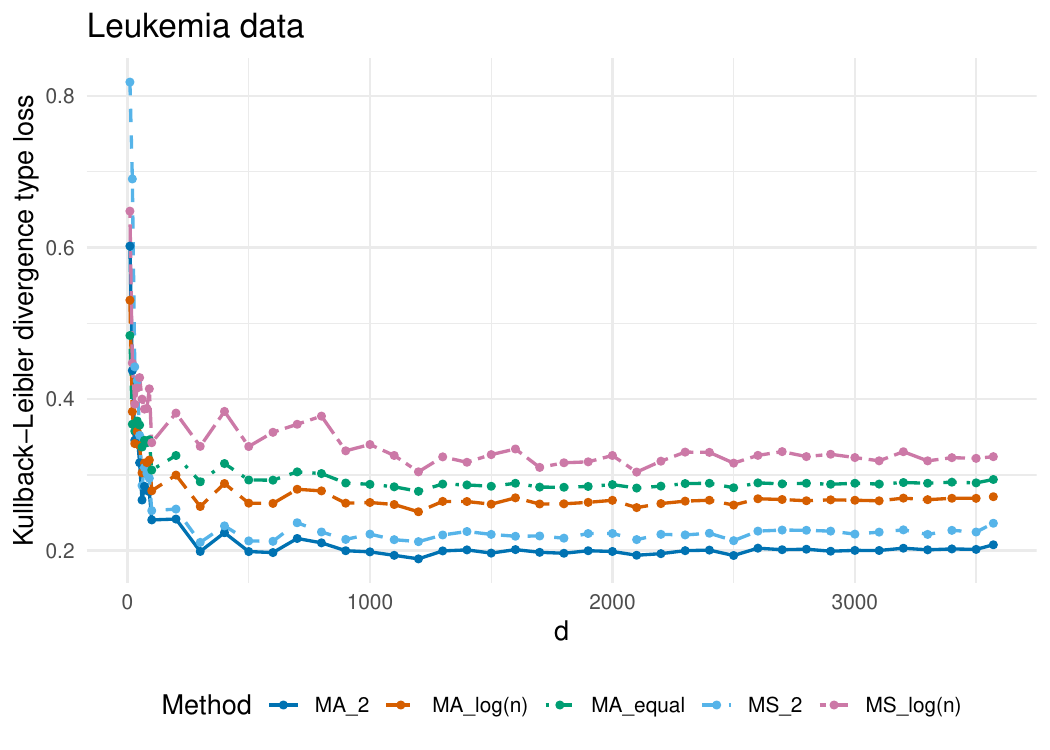}
\caption{Average Kullback-Leibler divergence type losses under different level of $d$ in the analysis of leukemia data.}
\label{fig:realdata_leukemia}
\end{figure}

To examine how prediction changes with the number of genes  involved in the regression, we fix $r_{\rm train}=0.6$ and include different numbers of genes in the regression.   Specifically, we set $d\in\{10, 20, \ldots,90, 100, 200,.., 3500, 3571\}$.  For each $d<3571$, we draw ten subsets of $d$ genes
without replacement from the full set of 3,571 genes and perform
100 repeated train--test splits for each subset. At $d=3571$,
we use all genes and perform 100 repeated train--test splits.  
Figure~\ref{fig:realdata_leukemia} reports the scatter plot of the average Kullback-Leibler divergence type losses under different $d$. The losses by different methods decrease sharply over the initial part of the dimension grid and becomes stabilized when $d\ge1000$. It is also seen that $\MA_2$ is always the best method when $d\ge 500$. 

\clearpage
\subsection{Survey of Consumer Finances (2016)}
\label{sec:realdata_scf}
We employ a dataset from the 2016 Survey of Consumer Finances (SCF) to examine how household financial characteristics help predict whether any loan or mortgage payment was late or missed during the preceding year. The SCF provides detailed household balance sheets and repayment histories.\footnote{The public data and survey documentation are available at \url{https://www.federalreserve.gov/econres/scf_2016.htm}.} 

Our sample consists of 4,744 households for whom the repayment question is applicable \citep{FederalReserveSCF2016}.
We select demographic and financial variables from the SCF public files and construct additional measures from their components, yielding 57 baseline variables. These variables are organized into four groups covering income and employment, liquid financial resources, debt balances and payments, and housing and other less liquid assets. Each group contains the same eight core variables describing demographics, normal income, and total monthly debt payments.
Categorical variables, such as education and employment status, are represented by indicators, and binary indicators are retained directly. Following \citet{BellemareWichman2020}, numerical variables are first transformed using the inverse hyperbolic sine function, which compresses large financial amounts while retaining zero and negative values. Natural cubic splines are then used to allow smooth nonlinear relationships with repayment difficulties. After indicator coding and spline expansion, the 57 baseline variables  become 161 covariates.
Further, interactions are introduced for 25 selected pairs of variables within their financial groups. For example, debt payments are interacted with income and with liquid balances. For each pair,  following the framework of \citet[Chapter~5]{HastieTibshiraniFriedman2009}, interaction terms are formed from all products of the encoded predictors associated with its two baseline variables. 
After constant and duplicate terms are removed, these pairs yield 200 interaction terms, giving an expanded  covariate set of size 361. Appendix~\ref{app:scf} gives the variable definitions and construction details, together with the economic rationale and relevant references.

The original survey contains missing data in both the repayment response and financial covariates, including income measures.  To accommodate the effect of missing data, we use the five imputed datasets provided by the SCF. The survey-weighted proportion of households with late or missed payments, averaged over the five imputed datasets, is 17.46\%. For each imputed dataset, we set $Y_i=1$ if household $i$ reported any late or missed loan or mortgage payment in the preceding year, and $Y_i=0$ otherwise. For each training proportion $r_\train$, we generate 1,000 random train–test splits by stratifying households according to repayment status with the training sample size $n_{\rm train} = r_{\train}n$. Within each split, we use the same training and test households in all five imputed datasets. For each imputed dataset, we fit ten logistic regression models with $\LASSO$ penalty in each of the four financial groups using the training households. In group $g$, we use penalty parameters $\lambda_{gj}=c_j\{\log(q_g)/n_{\train}\}^{1/2}$, where $q_g$ is the number of predictors in that group and $c_1,\ldots,c_{10}$ are prespecified constants shared across groups. This yields 40 candidate models per imputed dataset. We use the same training data to estimate the model averaging weights and to select a model under each model selection criterion. Candidate fitting, model averaging, and model selection are all carried out without survey weights.

To evaluate prediction, let $\widehat p_i$ be the predicted probability of $Y_i=1$ for test household $i$, and let $a_i$ be its SCF survey weight. For the test set $\mathcal T$, we compute the survey-weighted binary log loss
\begin{equation}\label{eq:scf-test-loss}
\operatorname{LogLoss}_{a}
=-\frac{\sum_{i\in\mathcal T}a_i
\{Y_i\log(\widehat p_i)+(1-Y_i)\log(1-\widehat p_i)\}}
{\sum_{i\in\mathcal T}a_i}.
\end{equation}
The survey weights account for unequal selection probabilities and survey nonresponse \citep{FederalReserveSCF2016}, which are only adopted to evaluate test loss. 

\subsubsection{Comparing the prediction performance under different training sample size}
\label{sec:scf-fixed-dimension}
We first compare our method with different competing methods using the 361-dimensional covariate set constructed from the 25 selected variable pairs. For each training proportion $r_{\train}\in\{0.6,0.7\}$, we perform 1,000 repeated household-level train--test splits and summarize the split-level losses.
In each split, we match the candidate models across the five completed datasets by covariate group and position on the penalty grid. We average the survey-weighted test losses of each matched candidate across the five datasets. Under different selection of $r_\train$, we also compute the model similarity measure $\zeta$ from the resulting candidate losses across the 1,000 splits.

In Table~\ref{tab:scf2016},   our $\MA_2$ and $\MA_{\log(n)}$ outperform their  corresponding model selection counterparts and equal-weight averaging  in all the settings and $\MA_2$ yields the best prediction. It is also seen that in the current case study, the similarity between different candidate models are relatively higher ($\zeta>0.85$), which is the possible reason that the advantage of our method over its equal weight counterpart is less pronounced, in comparison to the results in Table \ref{tab:leukemia}, where $\zeta<0.6$.

\begin{table}[htbp]
\centering
\small
\resizebox{\linewidth}{!}{
\begin{tabular}{lrrrrrrrrrr}
\toprule
 & \multicolumn{5}{c}{$r_{\train}=0.7$ ($\zeta=0.8522$)} & \multicolumn{5}{c}{$r_{\train}=0.6$ ($\zeta=0.8552$)} \\
\cmidrule(lr){2-6} \cmidrule(lr){7-11}
Statistic & $\MA_2$ & $\MA_{\log(n)}$ & $\MA_\eqw$ & $\MS_2$ & $\mathrm{MS}_{\log(n)}$ & $\MA_2$ & $\MA_{\log(n)}$ & $\MA_\eqw$ & $\MS_2$ & $\MS_{\log(n)}$ \\
\midrule
Mean & 0.4065 & 0.4087 & 0.4189 & 0.4100 & 0.4118 & 0.4073 & 0.4100 & 0.4203 & 0.4109 & 0.4129 \\
SD & 0.0067 & 0.0067 & 0.0060 & 0.0072 & 0.0071 & 0.0055 & 0.0055 & 0.0048 & 0.0061 & 0.0060 \\
25\% & 0.4021 & 0.4042 & 0.4148 & 0.4050 & 0.4069 & 0.4037 & 0.4064 & 0.4171 & 0.4066 & 0.4089 \\
50\% & 0.4061 & 0.4083 & 0.4187 & 0.4096 & 0.4114 & 0.4072 & 0.4099 & 0.4202 & 0.4106 & 0.4127 \\
75\% & 0.4105 & 0.4128 & 0.4227 & 0.4143 & 0.4160 & 0.4109 & 0.4135 & 0.4234 & 0.4149 & 0.4170 \\
\bottomrule
\end{tabular}}
\caption{Results for the comparison of survey-weighted losses by different methods in the analysis of SCF data.}
\label{tab:scf2016}
\end{table}

\subsubsection{Assessing the scaling law of prediction loss}
Next, we examine how prediction loss changes as the set of covariates expands. Using the coding and spline expansion described above, the eight core variables shared by the four financial groups yield 31 covariates, and all 57 baseline variables yield 161 covariates. We add the 200 interaction terms from the 25 pairs listed in Table~\ref{tab:scf_pairs} to obtain the 361 covariates used in Table~\ref{tab:scf2016}. We then add interactions between more pairs of baseline variables within the same financial group to obtain predictor sets of approximately 1,000, 2,000, and 6,289 dimensions. Appendix~\ref{app:scf} describes how these sets are constructed.
For all six covariate sets, we use the same first 100 of the 1,000 train--test splits at \(r_\train=0.6\) as in Section~\ref{sec:scf-fixed-dimension}. For each method and covariate set, we compute the survey-weighted test loss in \eqref{eq:scf-test-loss} separately for each of the five completed datasets. We average these losses within each split and then across the 100 splits.

\begin{figure}[htbp]
\centering
\includegraphics[width=\textwidth]{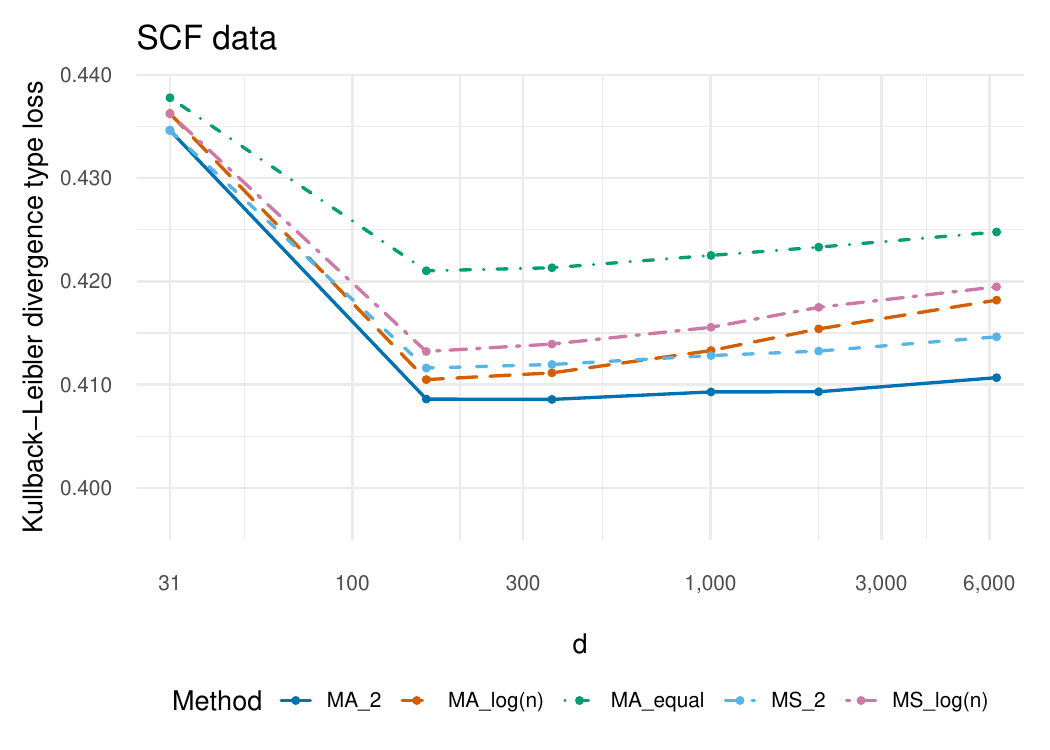}
\caption{Average survey-weighted losses for different values of $d$ in the analysis of the SCF data.}
\label{fig:realdata_scf2016}
\end{figure}

In Figure~\ref{fig:realdata_scf2016}, the mean test loss of $\mathrm{MA}_2$ decreases as the covariate set expands from the common core to the 361-dimensional set. The losses of different methods decrease rapidly when $d$ increases from 31 to 161 and become stabilized when $d\ge 200$. It is also seen that $\MA_2$ is always the best method in all settings.

\section{Concluding remarks}
We develop a general framework for model averaging with high-dimensional covariates. Candidate models are fitted by penalized $M$-estimation with the $\LASSO$ penalty and the weights are chosen using a penalized divergence with a penalty based on the degrees-of-freedom. The divergence measure may differ from the fitting criterion and is allowed to be not differentiable. To assess the behavior of penalized $M$-estimator under possible model misspecification, we define the quasi-true value with sparsity and establish the nonasymptotic uniform bounds for the candidate estimators. The finite-sample properties for relative prediction loss and excess risk of the model averaging estimation are then rigorously established. We also investigate the scaling law that characterizes how the excess risk of the proposed procedure depends on the sample size, covariate dimension, and number of candidate models. We conduct extensive simulation studies in high-dimensional probit, logistic, and Poisson regressions. In many of the settings considered, our proposed $\MA$ procedure yields promising prediction performance over its model selection counterparts and equal-weight averaging. We then apply our $\MA$ method in the analysis of Leukemia and 2016 Survey of Consumer Finances dataset and the results further support the superiority of our method and verify the theoretical findings in practical situations. 

We also identify a promising direction for future research, including high-dimensional $\MA$ in pretrained large models and large language models. These models are high-dimensional and trained on different data or with different objectives may provide more information for the same downstream task. How to develop appropriate weighting scheme with uncertainty guarantee in these setting is difficult in general and still remains open. 

\newpage
 \bibliographystyle{apalike}
 \bibliography{MAHighbib}

\end{document}